\documentclass[iop]{emulateapj}

\usepackage[utf8]{inputenc} 
\usepackage[T1]{fontenc}    
\usepackage{hyperref}       
\usepackage{placeins}       
\usepackage{url}            
\usepackage{booktabs}       
\usepackage{amsfonts}       
\usepackage{amsmath}        
\usepackage{amssymb}        
\usepackage{microtype}      
\usepackage{graphicx}       
\usepackage{array}[=2016-10-06]
\usepackage{tabularx}       
\usepackage{pgfplots}       
\usepackage{tikz}           
\usepackage{xurl}
\pgfplotsset{compat=1.18}
\usepackage{makecell}
\usepackage[mathlines]{lineno}

\defcitealias{Myles_2021}{Myles \& Alarcón et al. (2021)}

\usetikzlibrary{shapes.geometric, arrows}
\tikzstyle{process} = [rectangle, rounded corners, minimum width=3cm, minimum height=1cm, text centered, draw=black, fill=orange!30]
\tikzstyle{merge} = [rectangle, minimum width=3cm, minimum height=1cm, text centered, draw=black, fill=yellow!30]
\tikzstyle{cut} = [rectangle, minimum width=3cm, minimum height=1cm, text centered, draw=black, fill=red!30]
\tikzstyle{process} = [rectangle, minimum width=3cm, minimum height=1cm, text centered, draw=black, fill=orange!30]
\tikzstyle{decision} = [diamond, minimum width=3cm, minimum height=1cm, text centered, draw=black, fill=green!30]
\tikzstyle{arrow} = [thick,->,>=stealth]
\usetikzlibrary{positioning,arrows.meta,shapes.geometric}

\newcommand\gandalf[1]{{\textsc{Gandalf}}}
\newcommand\balrog[1]{{\textsc{Balrog}}}
\newcommand\gpc[1]{{\textsc{gPC}}}
\newcommand\gnf[1]{{\textsc{gNF}}}
\newcommand\metacalibration[1]{{\texttt{Metacalibration}}}

\makeatletter
\renewcommand\cite{\citep}
\makeatother

\begin{document}

\vspace*{-\headsep}\vspace*{\headheight}
\footnotesize \hfill FERMILAB-PUB-26-0832-PPD\\
\vspace*{-\headsep}\vspace*{\headheight}
\footnotesize \hfill DES-2026-0987

\title{\gandalf{} - Emulating the Galaxy Survey Transfer Function for Photometric Redshift Calibration}

\def\andname{}

\author{
P.~Gebhardt\altaffilmark{1},
J.~Myles\altaffilmark{2},
D.~Gruen\altaffilmark{1,3},
S.~Everett\altaffilmark{4},
L.~Tortorelli\altaffilmark{5,1},
S.~Fischbacher\altaffilmark{5},
G.~M.~Bernstein\altaffilmark{6},
B.~Yin\altaffilmark{7},
E.~M.~Huff\altaffilmark{4,8},
N.~Kuropatkin\altaffilmark{9},
Y.~Zhang\altaffilmark{10},
M.~Aguena\altaffilmark{11,12},
A.~Alarcon\altaffilmark{13},
S.~Allam\altaffilmark{9},
D.~Bacon\altaffilmark{14},
D.~Brooks\altaffilmark{15},
D.~L.~Burke\altaffilmark{16,17},
R.~Camilleri\altaffilmark{18},
J.~Carretero\altaffilmark{19},
L.~N.~da Costa\altaffilmark{12},
T.~M.~Davis\altaffilmark{18},
J.~De~Vicente\altaffilmark{20},
S.~Desai\altaffilmark{21},
J.~Garc\'ia-Bellido\altaffilmark{22},
G.~Giannini\altaffilmark{13,23},
D.~L.~Hollowood\altaffilmark{24},
K.~Honscheid\altaffilmark{25,26},
O.~Lahav\altaffilmark{15},
J.~L.~Marshall\altaffilmark{27},
J. Mena-Fern{\'a}ndez\altaffilmark{28,29},
R.~Miquel\altaffilmark{30,19},
A.~A.~Plazas~Malag\'on\altaffilmark{16,17},
S.~Samuroff\altaffilmark{31,19},
E.~Sanchez\altaffilmark{20},
D.~Sanchez Cid\altaffilmark{20,32},
I.~Sevilla-Noarbe\altaffilmark{20},
E.~Suchyta\altaffilmark{33},
M.~E.~C.~Swanson\altaffilmark{34},
V.~Vikram\altaffilmark{35},
N.~Weaverdyck\altaffilmark{36,37},
and P.~Wiseman\altaffilmark{38}
\\ \vspace{0.2cm} (DES Collaboration) \\
}

\affil{$^{1}$ University Observatory, LMU Faculty of Physics, Scheinerstr. 1, 81679 Munich, Germany}
\affil{$^{2}$ Department of Astrophysical Sciences, Princeton University, Peyton Hall, Princeton, NJ 08544, USA}
\affil{$^{3}$ Excellence Cluster ORIGINS, Boltzmannstr. 2, 85748 Garching, Germany}
\affil{$^{4}$ California Institute of Technology, 1200 East California Blvd, MC 249-17, Pasadena, CA 91125, USA}
\affil{$^{5}$ Department of Physics, ETH Zurich, Wolfgang-Pauli-Strasse 16, CH-8093 Zurich, Switzerland}
\affil{$^{6}$ Department of Physics and Astronomy, University of Pennsylvania, Philadelphia, PA 19104, USA}
\affil{$^{7}$ Department of Physics, Duke University Durham, NC 27708, USA}
\affil{$^{8}$ Jet Propulsion Laboratory, California Institute of Technology, 4800 Oak Grove Dr., Pasadena, CA 91109, USA}
\affil{$^{9}$ Fermi National Accelerator Laboratory, P. O. Box 500, Batavia, IL 60510, USA}
\affil{$^{10}$ Cerro Tololo Inter-American Observatory, NSF's National Optical-Infrared Astronomy Research Laboratory, Casilla 603, La Serena, Chile}
\affil{$^{11}$ INAF-Osservatorio Astronomico di Trieste, via G. B. Tiepolo 11, I-34143 Trieste, Italy}
\affil{$^{12}$ Laborat\'orio Interinstitucional de e-Astronomia - LIneA, Av. Pastor Martin Luther King Jr, 126 Del Castilho, Nova Am\'erica Offices, Torre 3000/sala 817 CEP: 20765-000, Brazil}
\affil{$^{13}$ Institute of Space Sciences (ICE, CSIC),  Campus UAB, Carrer de Can Magrans, s/n,  08193 Barcelona, Spain}
\affil{$^{14}$ Institute of Cosmology and Gravitation, University of Portsmouth, Portsmouth, PO1 3FX, UK}
\affil{$^{15}$ Department of Physics \& Astronomy, University College London, Gower Street, London, WC1E 6BT, UK}
\affil{$^{16}$ Kavli Institute for Particle Astrophysics \& Cosmology, P. O. Box 2450, Stanford University, Stanford, CA 94305, USA}
\affil{$^{17}$ SLAC National Accelerator Laboratory, Menlo Park, CA 94025, USA}
\affil{$^{18}$ School of Mathematics and Physics, University of Queensland,  Brisbane, QLD 4072, Australia}
\affil{$^{19}$ Institut de F\'{\i}sica d'Altes Energies (IFAE), The Barcelona Institute of Science and Technology, Campus UAB, 08193 Bellaterra (Barcelona) Spain}
\affil{$^{20}$ Centro de Investigaciones Energ\'eticas, Medioambientales y Tecnol\'ogicas (CIEMAT), Madrid, Spain}
\affil{$^{21}$ Department of Physics, IIT Hyderabad, Kandi, Telangana 502285, India}
\affil{$^{22}$ Instituto de Fisica Teorica UAM/CSIC, Universidad Autonoma de Madrid, 28049 Madrid, Spain}
\affil{$^{23}$ Kavli Institute for Cosmological Physics, University of Chicago, Chicago, IL 60637, USA}
\affil{$^{24}$ Santa Cruz Institute for Particle Physics, Santa Cruz, CA 95064, USA}
\affil{$^{25}$ Center for Cosmology and Astro-Particle Physics, The Ohio State University, Columbus, OH 43210, USA}
\affil{$^{26}$ Department of Physics, The Ohio State University, Columbus, OH 43210, USA}
\affil{$^{27}$ George P. and Cynthia Woods Mitchell Institute for Fundamental Physics and Astronomy, and Department of Physics and Astronomy, Texas A\&M University, College Station, TX 77843,  USA}
\affil{$^{28}$ Aix Marseille Univ, CNRS/IN2P3, CPPM, Marseille, France}
\affil{$^{29}$ Universit\'e Grenoble Alpes, CNRS, LPSC-IN2P3, 38000 Grenoble, France}
\affil{$^{30}$ Instituci\'o Catalana de Recerca i Estudis Avan\c{c}ats, E-08010 Barcelona, Spain}
\affil{$^{31}$ Department of Physics, Northeastern University, Boston, MA 02115, USA}
\affil{$^{32}$ Physik-Institut, University of ZÃ¼rich, Winterthurerstrasse 190, CH-8057 ZÃ¼rich, Switzerland}
\affil{$^{33}$ Computer Science and Mathematics Division, Oak Ridge National Laboratory, Oak Ridge, TN 37831}
\affil{$^{34}$ Center for Astrophysical Surveys, National Center for Supercomputing Applications, 1205 West Clark St., Urbana, IL 61801, USA}
\affil{$^{35}$ Central University of Kerala, Karasgod, Kerala, India - 671316}
\affil{$^{36}$ Berkeley Center for Cosmological Physics, Department of Physics, University of California, Berkeley, CA 94720, US}
\affil{$^{37}$ Lawrence Berkeley National Laboratory, 1 Cyclotron Road, Berkeley, CA 94720, USA}
\affil{$^{38}$ School of Physics and Astronomy, University of Southampton,  Southampton, SO17 1BJ, UK}



\begin{abstract}
    Characterizing the galaxy survey transfer function that maps intrinsic galaxy properties to observed photometry is essential for calibrating lensing signals to infer cosmological physics. This transfer function influences the observed galaxy sample through selection biases and measurement effects that depend on varying observing conditions, which complicates calibration of galaxy sample properties including redshift distributions, clustering, and lensing statistics. In this work, we present \gandalf{}, an efficient emulator for the \balrog{} synthetic source injection technique. The \balrog{} injection pipeline developed in the Dark Energy Survey (DES) injects well-characterized deep-field galaxies into images, which are then reprocessed through the DES photometric pipeline to build a dataset with both `true' and `observed' photometric properties. However, the high computational cost of \balrog{} limits its scalability for upcoming large surveys.
    \gandalf{} is a machine-learning emulator that efficiently generates \balrog{}-like catalogs by combining a probabilistic classifier with a conditional normalizing flow to jointly model galaxy selection effects and the photometric measurement process. We obtain tomographic bin mean-redshift differences of $\Delta_{\langle z\rangle}=(0.0049,\ -0.0028,\ -0.0123,\ -0.0071)$ when using \gandalf{} to emulate the DES Year 3 transfer function for photometric redshift calibration. These results indicate that \gandalf{} can complement \balrog{} by efficiently generating additional catalogs from a model trained on a finite set of image-level injections.
\end{abstract}



\section{Introduction}
    Understanding the nature of dark energy remains one of the most important open questions in cosmology. One way to constrain its properties is to study how the matter distribution evolves over cosmic time \citep{Dodelson2016}. A key observational probe of the matter distribution is galaxy weak gravitational lensing (WL), wherein the apparent shapes of distant source galaxies are distorted by the gravitational potential of foreground structures \citep{Mandelbaum_2018}. As WL surveys grow in area and depth, the number of source galaxies used for cosmological analyses is increasing substantially, from $\mathcal{O}(10^8)$ galaxies in the DES Year 6 weak-lensing shape catalog to the $\mathcal{O}(10^9)$ galaxies expected from the Vera C. Rubin Observatory Legacy Survey of Space and Time (LSST) \citep{thedarkenergysurveycollaboration2005darkenergysurvey, lsstdarkenergysciencecollaboration2012largesynopticsurveytelescope}. As a result, statistical uncertainties in the lensing signal decrease, while systematic uncertainties become increasingly important. In this regime, a precise calibration of photometric systematic effects is crucial.

    \begin{figure}[ht]
        \centering
        \includegraphics[width=.86\columnwidth, trim=20 20 20 10, clip]{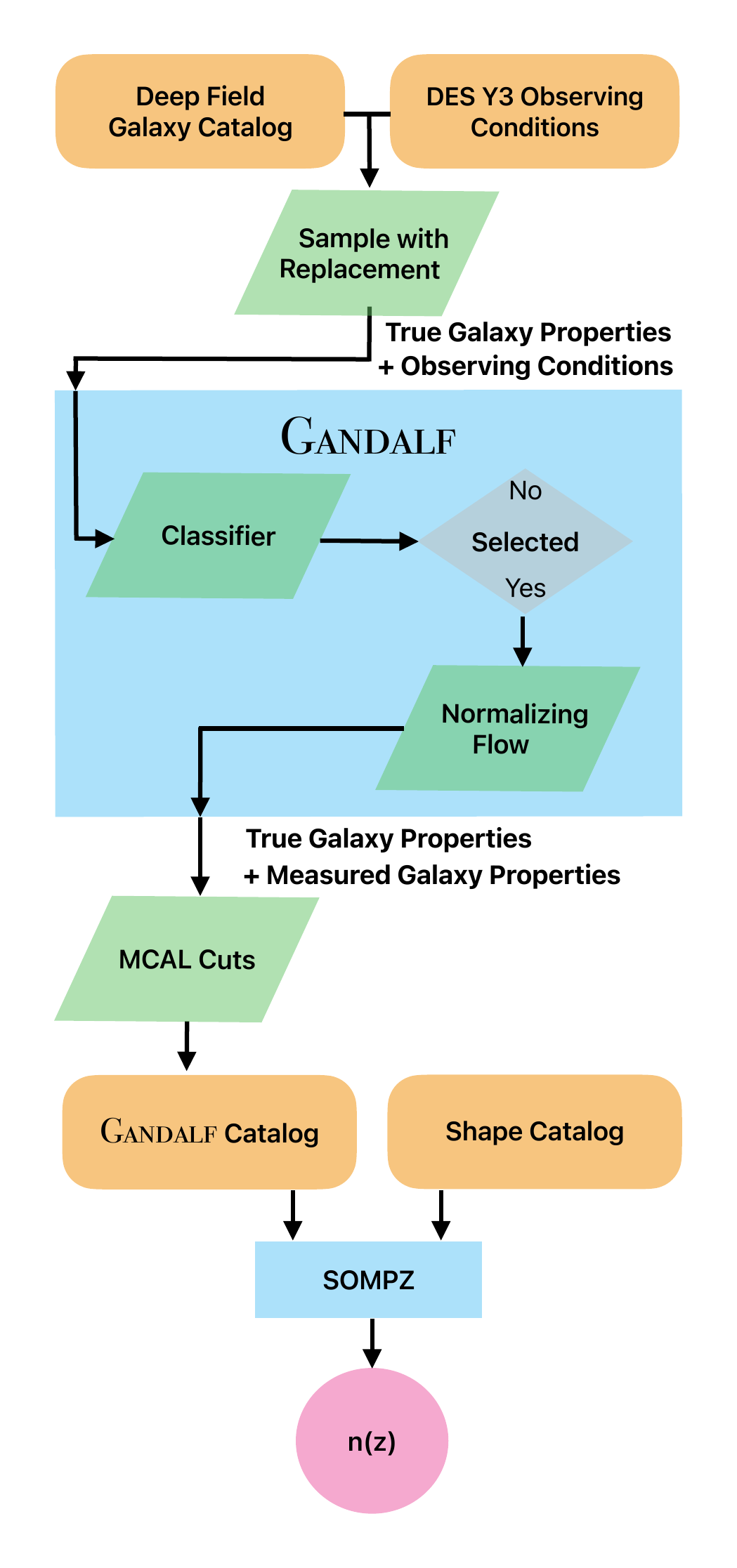}
        \caption{Schematic overview of redshift distribution inference with \gandalf{}. Deep-field galaxy properties and DES Y3 observing conditions are passed to the trained classifier. The classifier adds a selection flag to the input data and passes only selected objects to the normalizing flow. The normalizing flow then generates measured properties. We apply the \metacalibration{} cuts to the normalizing flow output and store the resulting objects in the \gandalf{} catalog. This catalog is then used, together with the weak-lensing shape catalog, as input to the SOMPZ pipeline to estimate $n(z)$.}
        \label{fig:gaNdalF_work_flow}
    \end{figure}
    
    Biases in redshift distributions propagate through the lensing kernel into the predicted signals and hence bias inferred cosmological parameters \citep{Mandelbaum_2018, Myles_2021, Yin2025}. This was demonstrated e.g.~by recent KiDS results, where a revised treatment of source selection and redshift calibration produced a substantial shift in $S_8$ \citep{wright2025kidslegacyredshiftdistributionscalibration}.
    
    Galaxy weak-lensing surveys, such as DES \citep{thedarkenergysurveycollaboration2005darkenergysurvey}, the Kilo-Degree Survey (KiDS) \citep{DeJong_2012}, and the Hyper Suprime-Cam Subaru Strategic Program (HSC) \citep{Aihara_2017}, depend on accurate redshift estimates for source galaxies \cite{bartelmann2016weakgravitationallensing, Hoekstra_2006, Jarvis_2006} to interpret galaxy shape correlations as lensing. These surveys must infer redshift from noisy broadband photometry.
    
    Redshift estimation can be formulated as a Bayesian inference problem, where the posterior probability of redshift given the observed photometric data is
    \begin{equation}
        p(z \mid \mathrm{data}) \propto p(\mathrm{data} \mid z, \mathrm{SED})\,p(z, \mathrm{SED}).
        \label{eq:bayes}
    \end{equation}
    Here, $p(\mathrm{data} \mid z, \mathrm{SED})$ describes the likelihood of observing the photometric data for a galaxy at redshift $z$ with an intrinsic spectral energy distribution (SED), while $p(z,\mathrm{SED})$ encodes prior information about the galaxy population.
    
    Both terms entering this inference can present challenges. The prior $p(z,\mathrm{SED})$ depends on an accurate representation of the underlying galaxy population and may be difficult to constrain when calibration samples are incomplete or unrepresentative. This is particularly problematic because different combinations of redshift and SED can produce similar observed colors (e.g., Figure~1 of \citealt{Buchs_2019}).
    
    The likelihood $p(\mathrm{data} \mid z,\mathrm{SED})$, in turn, is complicated by the observational processes that map intrinsic galaxy properties to the measured photometry. Measurement noise and observing conditions affect the measured colors used for redshift inference and the selection of the source sample. In particular, observational selection causes a bias of, and noisy measurement processes a modification of, the fluxes and colors used for photometric-redshift inference. We summarize their combined effect by the survey transfer function, which describes the mapping from intrinsic galaxy properties to the measured photometry used to select galaxies into the weak lensing source sample and infer its redshift distribution. Especially for galaxies near the detection limit, which pose the majority of the sample used for lensing measurements, this transfer function is commonly highly complex and non-linear. An accurate characterization of the survey transfer function is therefore required in order to calibrate the redshift distribution well.

    \begin{table*}[htbp]
        \centering
        \caption{
        Selection criteria used to define $s_{\rm galaxy}$, $s_{\rm train}$ and $s_{\rm mcal}$. The training selection is deliberately broader than the DES Y3 \metacalibration{} catalog source selection to increase the number of physically plausible objects available for normalizing-flow training. The downstream $s_{\rm mcal}$ selection reproduces the source-galaxy selection criteria used in the primary DES Y3 galaxy-lensing analyses. All listed criteria are applied after the common parent-sample cuts defining $s_{\rm galaxy}=1$. The binary-star-like object cut is defined as $\sqrt{e_1^2+e_2^2}>0.8$ and $\log_{10}(T)<(23.5-m_r)/2.5$ and will remove objects that fulfill both criteria to reduce binary-star contamination. A brief description of the quantities are given in  Appendix~\ref{ap:training_data}.}
        \label{tab:gandalf_training_selection}
        \renewcommand{\arraystretch}{1.2}
        \setlength{\tabcolsep}{6pt}
        \begin{tabular}{llll}
            \hline
            Quantity & $s_{\rm galaxy}$ & $s_{\rm train}$ & $s_{\rm mcal}$ \\
            \hline
            Parent sample & \balrog{} & $s_{\rm galaxy}=1$ & $s_{\rm train}=1$ \\
            Foreground & \texttt{flags\_foreground} $= 0$ & -- & -- \\
            Bad Regions & \texttt{flags\_badregions} $< 2$ & -- & -- \\
            Footprint & \texttt{flags\_footprint} $= 1$ & -- & -- \\
            Match Flag & \texttt{match\_flag\_1.5\_asec} $< 2$ & -- & -- \\
            Detection & -- & $d=1$ & -- \\
            Object class & -- & \texttt{extended\_class\_sof} $\geq 2$ & -- \\
            GOLD flags & -- & \texttt{flags\_gold} $< 2$ & -- \\
            Signal-to-noise & -- & $1 < \mathrm{S/N} < 2000$ & $10 < \mathrm{S/N} < 1000$ \\
            Size ratio & -- & \texttt{size\_ratio} $> 0.1$ & \texttt{size\_ratio} $> 0.5$ \\
            Size $T$ [$\mathrm{arcsec}^2$] & -- & $T < 20$ & $T < 10$ \\
            Additional shear cut & -- & -- & not $(T > 2 \ \mathrm{and}\ \mathrm{S/N} < 30)$ \\
            $i$-band magnitude & -- & $16 < i < 30$ & $18 < i < 23.5$ \\
            $r,z$-band magnitudes & -- & $13 < r,z < 32$ & $15 < r,z < 26$ \\
            $r-i$ color & -- & $-3.5 < r-i < 6$ & $-1.5 < r-i < 4$ \\
            $z-i$ color & -- & $-6 < z-i < 3.5$ & $-4 < z-i < 1.5$ \\
            Binary-star-like objects & -- & removed & -- \\
            \hline
        \end{tabular}
    \end{table*}

    To address the challenges of photometric redshift calibration, data-driven techniques such as Self-Organizing Map $p(z)$ (SOMPZ) have been developed \citep{Buchs_2019, Myles_2021, Sanchez_2018, campos2024enhancingweaklensingredshift}. In the SOMPZ formalism, the redshift distribution of the wide-field source sample can be written as
    \begin{equation}
        p(z|\hat{\boldsymbol{c}}) \approx
        \int
        p(z|\boldsymbol{c})\,
        p(\boldsymbol{c}|\hat{\boldsymbol{c}})\,
        \mathrm{d}\boldsymbol{c},
        \label{eq:sompz_conceptual}
    \end{equation}
    where $\boldsymbol{c}$ denotes the intrinsic deep-field galaxy properties and $\hat{\boldsymbol{c}}$ denotes the measured wide-field properties. The conditional distribution $p(\boldsymbol{c}|\hat{\boldsymbol{c}})$ is obtained using Bayes' theorem, $p(\boldsymbol{c}|\hat{\boldsymbol{c}}) \propto p(\hat{\boldsymbol{c}}|\boldsymbol{c})p(\boldsymbol{c})$, where $p(\hat{\boldsymbol{c}}|\boldsymbol{c})$ is the survey transfer function defined above and $p(\boldsymbol{c})$ describes the distribution of intrinsic deep-field galaxy properties.
    
    In DES, this survey transfer function was sampled empirically using the \balrog{} image-injection pipeline introduced by \citet{Suchyta_2016} and applied to DES Y3 by \citet{Everett_2022} and to DES Y6 by \citet{Anbajagane2025}. \balrog{} injects high signal-to-noise deep-field galaxy model profiles into DES single-epoch images (i.e., individual survey exposures before coaddition) at different sky positions, using the real observing conditions and applying Galactic extinction based on the mean $E(B-V)$ of the corresponding injection tile, to provide samples from the survey transfer function. The modified images are then reprocessed with the DES photometric pipeline, producing a catalog in which each detected injected object can be linked both to its original deep-field properties and to its measured wide-field properties.
    
    The \balrog{} catalogs have already been used for DES redshift calibration. \citetalias{Myles_2021} applied SOMPZ to data for the first time with \balrog{} to estimate the mean redshift of the DES Year 3 source galaxy sample in four tomographic bins with uncertainties of approximately $\sigma_{\langle z \rangle } \sim 0.01$. For DES Y6, \citet{Anbajagane2025} extended \balrog{} to inject sources in the full DES footprint. Building on the Y3 analysis, \citet{Yin2025} applied the SOMPZ framework with the DES Y6 \balrog{} catalog to calibrate the redshift distributions of the weak-lensing source sample.
    
    While \balrog{} provides a high-fidelity, image-based estimate of the survey transfer function, generating sufficiently large injection samples remains computationally expensive. The DES Y6 \balrog{} catalog contains approximately 146 million injections across the full $\sim 5000\,\mathrm{deg}^2$ DES footprint. Despite the increase from DES Y3, this number still is far short of what would be required for studying spatial variation of galaxy density and galaxy properties without a large shot noise contribution. Producing the different Y6 \balrog{} runs required approximately eight million CPU-hours in total \citep{Anbajagane2025}. Although the optimized Y6 injection strategy substantially increased the number of usable injections, producing additional high-fidelity realizations still requires considerable computational resources.
    
    Overcoming this computational bottleneck could enable new applications of \balrog{}, including characterizing spatial variations in the survey redshift distribution, $n(z)$, and correcting for systematic effects in galaxy-clustering analyses. This motivates an emulator that can efficiently generate additional transfer-function samples after an initial \balrog{} training catalog has been produced.
    
    To address this, we introduce \gandalf{}, a machine-learning emulator of the \balrog{} transfer function designed to provide a computationally efficient complement to image-level injection simulations. \gandalf{} combines two neural networks: a probabilistic classifier 
    \begin{equation}
            p_{\boldsymbol{\omega}}
            \left(
                s_{\rm train}=1
                \mid
                \boldsymbol{c},\boldsymbol{\Theta}
            \right),
        \label{eq:selection_probability}
    \end{equation}
    
    and a conditional normalizing flow
    
    \begin{equation}
            p_{\boldsymbol{\phi}}
            \left(
                \hat{\boldsymbol{c}}
                \mid
                \boldsymbol{c},
                \boldsymbol{\Theta},
                s_{\rm train}=1
            \right),
        \label{eq:generative_probability}
    \end{equation}
    where $\boldsymbol{c}$ again denotes the intrinsic galaxy properties and $\boldsymbol{\Theta}$ denotes the observing conditions. The quantities $\boldsymbol{\omega}$ and $\boldsymbol{\phi}$ denote the learned parameters, including the weights and biases, of the classifier and normalizing flow, respectively \citep{Kobyzev_2021, papamakarios2018maskedautoregressiveflowdensity, germain2015mademaskedautoencoderdistribution, dinh2017densityestimationusingreal}. We additionally define three selection types. The indicator $s_{\rm galaxy}$ defines the parent sample obtained after applying the survey-footprint, masking, and injection-matching criteria (see Appendix~\ref{ap:training_data}). The training selection, defined by the cuts listed in Table~\ref{tab:gandalf_training_selection}, is denoted as $s_{\rm train}=1$. The final selection after applying \metacalibration{} cuts is defined as $s_{\rm mcal}$. The selection $s_{\rm mcal}$ is not learned by either network but is applied subsequently to the generated catalog of emulated measurements. Together, these two components emulate the selection and photometric measurement processes of the survey transfer function. Note that, in this analysis, the DES Y3 deep-field catalog is treated as an empirical sample from $p(\boldsymbol{c})$. \gandalf{} does not emulate this underlying deep-field galaxy distribution, but only the conditional mapping from deep-field properties to selected and measured wide-field properties. Thus, drawing objects from the deep-field catalog in our tests corresponds to drawing from the assumed $p(\boldsymbol{c})$.

    The architecture of \gandalf{} is conceptually similar to the approach proposed by \citet{Fischbacher_2025}, but differs in that \gandalf{} is trained directly on survey-derived \balrog{} data rather than on simulations and does not use explicit information about neighboring objects as input. In order to characterize the transfer function $p(\hat{\boldsymbol{c}}\mid\boldsymbol{c})$, the \balrog{} catalog includes unambiguous detections of injected sources as well as cases in which injections are blended with secondary GOLD detections (see Figure~7 of \citealt{Everett_2022}).\footnote{Note that we follow the recommended \balrog{} matching procedure by requiring $\texttt{match\_flag\_1.5\_asec}<2$. This removes ambiguous matches for which a brighter pre-existing GOLD object is found within $1.5$ arcsec of the injection.} As a result, the impact of blending is included in samples from $p(\hat{\boldsymbol{c}}\mid\boldsymbol{c})$. In contrast, from-scratch image-simulation methods know all neighboring galaxies, including those that are undetected, and their neighbor distributions vary with assumptions about the galaxy population. In such settings, conditioning the transfer function on a galaxy's environment can be possible and, in some cases, necessary \citep{Fischbacher_2025, Zhang_2026}.
    
    We train \gandalf{} on the DES Y3 \balrog{} catalog and observing conditions, using more than $21$ million injected objects for the classifier and more than 7 million training-selected objects for the normalizing flow. Figure~\ref{fig:gaNdalF_work_flow} illustrates how the trained \gandalf{} model is used to generate samples of the transfer function for redshift-distribution inference with SOMPZ.
    
    We describe the data used in model training and redshift distribution inference in \S~\ref{sec:data}. The \gandalf{} architecture is described in detail in \S~\ref{sec:gaNdalF_Architecture}. Results are presented in \S~\ref{sec:results}, followed by a discussion in \S~\ref{sec:discussion} and conclusions in \S~\ref{sec:conclusion}.


\section{Data}
    \label{sec:data}
    To emulate the survey transfer function, we train \gandalf{} on the DES Y3 \balrog{} samples (described in Section~\ref{subsec:desy3balcat}). The DES Y3 Deep Field catalog (described in Section~\ref{subsec:desy3df}) provides the truth-level galaxy properties used for the injected sources, while the recovered \balrog{} detections ($d=1$) provide the corresponding wide-field measurements after image-level injection and processing. Here, $d$ denotes whether an injected \balrog{} object is detected by the DES survey pipeline. We denote the subset of the parent galaxy sample $S_{\rm galaxy}$ with $d=1$ as $D$. The samples therefore follow the hierarchy\
    \begin{equation}\
        s_{\rm mcal}\
        \subset\
        s_{\rm train}\
        \subset\
        D\
        \subset\
        s_{\rm galaxy}.\
    \end{equation}\
    We additionally include DES Y3 Gold observing-condition quantities, described in Section~\ref{subsec:desy3_observing_conditions}, as inputs to \gandalf{}. This allows the emulator to condition the mapping from truth-level to measured galaxy properties on the local survey properties.
    
    Together, these catalogs define paired truth-level and measured galaxy properties, augmented by the observing conditions under which the measurements were obtained.
    
    The training selection $s_{\rm train}$ requires that an injected object is not only detected ($d=1$) by \balrog{}, but also passes the additional cuts listed in Table~\ref{tab:gandalf_training_selection}. This selection removes unphysical and poorly measured objects that would otherwise make the measured-property distributions difficult for the conditional normalizing flow to learn. In particular, these cuts are deliberately less restrictive than the final DES Y3 \metacalibration{} sample cuts ($s_{\rm mcal}$), to avoid the exclusion of objects that would indeed end up affecting the cosmological measurements, and at the same time to avoid training on distributions with hard boundaries that may cause edge effects of consequence to the final selection.

    The detection flag ($d=1$) and the \metacalibration{} signal-to-noise ratio refer to different stages of the measurement pipeline. An injection can be successfully detected and matched while having a low signal-to-noise ratio in the subsequent \metacalibration{} model fit. The lower limit $\mathrm{S/N}>1$ is therefore not a detection threshold, but a broad quality cut used to exclude poorly constrained measurements from the normalizing-flow training sample. The size parameter $T=I_{xx}+I_{yy}$ is the trace of the second-moment matrix of the fitted pre-PSF galaxy model and has units of $\mathrm{arcsec}^2$. The size ratio is defined as $T/T_{\rm PSF}$, where $T_{\rm PSF}$ is the corresponding PSF size \citep{Gatti_2021}.

    \subsection{DES Y3 \balrog{} Catalog}
        \label{subsec:desy3balcat}
        The fiducial DES Y3 \balrog{} sample combines two cosmology runs \texttt{main} and \texttt{aux} \citep{Everett_2022}. The \texttt{main} run covers 1,544 randomly selected DES Y3 tiles from the DES survey footprint and uses a composite \textit{riz} detection magnitude limit of 25.4, while the shallower \texttt{aux} run covers 497 tiles with a limiting magnitude of 24.5. The two runs contain 7.4 million and 3.9 million recovered detections, respectively, with detection fractions of 0.369 and 0.600. In this work we make the simplifying analysis choice of concatenating these catalogs to yield our training sample since both injection limiting magnitudes are significantly deeper than the lensing source galaxy selected sample.

        The \balrog{} image simulations are processed in the same wide-field measurement framework as the DES Y3 GOLD catalog (see Section~\ref{subsec:desy3goldcat}). The resulting output catalogs therefore contain both the original DES Y3 wide-field objects and the recovered \balrog{} injections. 

    \subsection{DES Y3 Deep Field Catalog}
        \label{subsec:desy3df}
        The DES Y3 Deep Field catalog provides the input galaxy population for the \balrog{} injections \citep{Hartley_2021}. It is based on repeated DECam observations of the DES supernova fields and the COSMOS field and contains nearly three million sources. For the DES Y3 \balrog{} simulations, objects are sampled from the \texttt{COADD\_TRUTH} catalog, which provides deep, high signal-to-noise measurements suitable for defining the truth-level galaxy properties. Rather than injecting the observed image stamps directly, \balrog{} uses parametric galaxy-profile fits obtained with \texttt{ngmix}, more precisely the bulge-disk model with a fixed relative scale radius (\texttt{BDF}), to generate idealized galaxy profiles that are inserted into the DES Y3 wide-field images.
        
    \subsection{DES Y3 Gold Catalog \texorpdfstring{and Observing-Condition Maps}{and Observing-Condition Maps}}
        \label{subsec:desy3goldcat}
        The parent DES dataset used for galaxy lensing measurements is the DES Y3 Gold catalog \cite{Sevilla-Noarbe_2021}, containing nearly $390$ million objects in the south Galactic cap. It was compiled from three years of observations with the 4m Blanco telescope at Cerro Tololo Inter-American Observatory (CTIO) in Chile, covering $\sim 5,000 \mathrm{deg}^2$ of the southern sky. Imaging was obtained with the Dark Energy Camera (DECam; \citealt{Flaugher_2015}) in \textit{grizY}.

        \label{subsec:desy3_observing_conditions}
        The DES Y3 Gold release also provides maps of observing conditions and survey properties across the footprint. These include quantities such as airmass, seeing, sky brightness, exposure time, and limiting magnitude, which together describe the local imaging quality and depth of the survey. Such variations affect the probability that an object is detected and measured, and can therefore imprint spatially varying selection effects on the observed galaxy sample.

    \subsubsection{\texorpdfstring{DES Y3 \metacalibration{} Shape Catalog}{DES Y3 Metacalibration Shape Catalog}}
        \label{subsec:shape_catalog}
        The DES Y3 \metacalibration{} shape catalog is a true subset originated from the DES Y3 Gold catalog \citep{Gatti_2021}. \metacalibration{} performs a separate multi-epoch fit to the $r$, $i$, and $z$-band images using simplified Gaussian galaxy and PSF models. Artificial shear is applied to produce four sheared versions of the measurements in addition to the unsheared measurements \citep{Sheldon_2017}. The quality and source-selection cuts ($s_{\rm mcal}$) used to define the weak-lensing sample are summarized in Table~\ref{tab:gandalf_training_selection}.

        A more detailed description of the shape catalog cuts can be found in \citealt{Gatti_2021}. After applying these cuts, the catalog contains $100{,}208{,}944$ galaxies.


\section{\gandalf{} Model Architecture}
    \label{sec:gaNdalF_Architecture}
    \gandalf{} emulates the functionality of \balrog{} using a combination of neural networks. The model consists of two components that reproduce complementary aspects of the \balrog{} transfer function: first, a probabilistic classifier that models whether an injected galaxy passes the relevant training selection cuts, and second, a conditional generative model that predicts the distribution of measured galaxy properties given intrinsic properties and observing conditions for the selected objects. The full framework is implemented in \texttt{PyTorch} \citep{paszke2019pytorchimperativestylehighperformance}.

    \subsection{Galaxy Selection Model}
        \label{subsec:detection_model}
    
        The galaxy selection model, a calibrated probabilistic classifier (\gpc{}), represents the first component of the \gandalf{} framework. Its purpose is to emulate the effective selection step performed by \balrog{}, namely whether an injected galaxy passes the relevant selection cuts. As introduced in Equation~\ref{eq:selection_probability}, the \gpc{} models the conditional probability that an object satisfies the combined training selection given its intrinsic properties and the observing conditions: $p_{\boldsymbol{\omega}}\left(s_{\rm train}=1\mid\boldsymbol{c},\boldsymbol{\Theta}\right)$. In this way, the classifier captures how the selection function depends on both galaxy properties and local observing conditions.

        Since the raw output of a neural network classifier is not necessarily calibrated as a probability, we apply a post-hoc probability-calibration step using isotonic regression \citep{Zadrozny_2002, NiculescuMizil_2005}. When generating emulated catalogs, the calibrated probability is used as the success probability of a Bernoulli distribution from which we sample $s_{\rm train}$.

        \begin{table*}[htbp]
            \centering
            \caption{Conditioned-upon and generated features used in \gandalf{}. The classifier and generative model use these intrinsic galaxy properties and observing-condition features as input. The classifier models the selection probability, while the generative model generates the given galaxy photometric properties as output.}
            \label{tab:input_output_features}
            
            \renewcommand{\arraystretch}{1.2}
            \setlength{\tabcolsep}{5pt}
            
            \begin{tabularx}{\textwidth}{>{\raggedright\arraybackslash}p{7.5cm}>{\raggedright\arraybackslash}p{5cm}>{\centering\arraybackslash}p{2.2cm}>{\centering\arraybackslash}p{1.8cm}}
                \toprule
                \textbf{Feature Name} & \textbf{Description} & \textbf{Range} & \textbf{Property Category} \\
                \midrule
                
                \midrule
                \multicolumn{4}{c}{\textbf{Inputs}} \\
                \midrule
                
                BDF\_MAG\_DERED\_CALIB\_{\{R, I, Z\}} 
                & BDF model magnitude 
                & [18, 26] 
                & Galaxy \\
                
                BDF\_MAG\_ERR\_DERED\_CALIB\_{\{R, I, Z\}} 
                & BDF magnitude error 
                & [0.001, 0.2] 
                & Galaxy \\
                
                Color BDF MAG \{R--I, I--Z\} 
                & BDF model colors
                & [-0.5, 2.5] 
                & Galaxy \\
                
                BDF\_G 
                & Galaxy ellipticity parameter
                & [0, 1] 
                & Galaxy \\
                
                BDF\_T 
                & Galaxy size parameter 
                & [0, 5] 
                & Galaxy \\
                
                AIRMASS\_WMEAN\_{\{R, I, Z\}} 
                & Mean airmass 
                & [1.0, 2.0] 
                & Obs. cond. \\
                
                FWHM\_WMEAN\_{\{R, I, Z\}} 
                & Mean PSF FWHM 
                & [0.5, 2.5] 
                & Obs. cond. \\
                
                MAGLIM\_{\{R, I, Z\}} 
                & Survey magnitude limit
                & [21, 25] 
                & Obs. cond. \\
                
                EBV\_SFD98 
                & Extinction map
                & [0.0, 0.1] 
                & Obs. cond. \\
                
                \midrule
                \multicolumn{4}{c}{\textbf{Outputs}} \\
                \midrule
                
                unsheared/mag\_{\{r, i, z\}} 
                & \metacalibration{} magnitude
                & [18, 26] 
                & Galaxy \\
                
                unsheared/mag\_err\_{\{r, i, z\}} 
                & \metacalibration{} mag error
                & [0.001, 0.2] 
                & Galaxy \\
                
                unsheared/snr 
                & Signal-to-noise ratio 
                & [10, 100] 
                & Galaxy \\
                
                unsheared/size\_ratio 
                & Size relative to PSF 
                & [0, 5] 
                & Galaxy \\
                
                unsheared/T 
                & \metacalibration{} size parameter 
                & [0, 3] 
                & Galaxy \\
                
                unsheared/e\_1 
                & Ellipticity component $e_1$ 
                & [-1, 1] 
                & Galaxy \\
                
                unsheared/e\_2 
                & Ellipticity component $e_2$ 
                & [-1, 1] 
                & Galaxy \\
                
                \bottomrule
            \end{tabularx}
        \end{table*}

        The \gpc{} network component uses a train--validation--test split of 35\%--15\%--50\%. The network parameters are optimized using only the training set, which contains approximately $7.5$ million objects. During each training run, the validation set, which contains approximately $3.2$ million objects, is used to calculate the validation loss and monitor model performance. The validation results across training runs are also used to guide the choice of architecture and hyperparameters. The test set is not used for training, validation-loss monitoring, or model selection and is reserved for the final evaluation and for generating independent \gandalf{} samples. Further details on the data-preprocessing steps are provided in Section~\ref{sec:data}.

        The network architecture and hyperparameters were optimized on the validation set using Ray Tune \citep{liaw2018tune}, with Optuna \citep{akiba2019optuna} as the hyperparameter search algorithm. The search varied the network depth, batch size, learning rate, and dropout rate. The best-performing configuration uses a batch size of $16{,}384$, a learning rate of $6.12\times10^{-5}$, and a dropout rate of $0.2$. This model was trained for $71$ epochs.
    
        Further technical details on the \gpc{}, including the mapping from network outputs to calibrated selection probability are described in Appendix~\ref{subap:probabilistic_classifier}.



    \subsection{Galaxy Property Generative Model}
        \label{subsec:generative_model}
    
        The second component of \gandalf{}, a conditional normalizing flow (\gnf{}), models the measured galaxy properties after an object has been retained by the selection model. Its purpose is to emulate the observational distortions associated with the measurement process, including noise, blending, and the impact of spatially varying atmospheric extinction on the measured photometry and shape-related quantities.
    
        As introduced in Equation~\ref{eq:generative_probability}, the \gnf{} models the full multivariate conditional distribution of the observed quantities, including their correlations: $p_{\boldsymbol{\phi}}\left(\hat{\boldsymbol{c}}\mid\boldsymbol{c},\boldsymbol{\Theta},s_{\rm train}=1\right)$. This allows \gandalf{} to generate stochastic realizations rather than predicting only their mean values \citep{Kobyzev_2021}.
    
        The flow architecture is based on a Masked Autoregressive Flow (MAF), which provides an efficient likelihood model for high-dimensional conditional distributions \citep{papamakarios2018maskedautoregressiveflowdensity}. To improve training stability and feature mixing across flow blocks, the architecture also uses normalization and permutation layers inspired by Real NVP \citep{dinh2017densityestimationusingreal}. 
    
        In particular, our normalizing flow model consists of $8$ conditional autoregressive flow blocks. Each block uses a Masked Autoencoder for Distribution Estimation (MADE)-based transformation with hidden width $256$ and $\tanh$ activations, followed by normalization and feature permutation layers. The normalizing flow uses the same train--validation--test assignments as the classifier, restricted to objects with $s_{\rm train}=1$. The model is trained for $100$ epochs using a batch size of $512$ and a learning rate of $2.66\times10^{-3}$. This configuration was optimized on the validation set using the same Ray Tune and Optuna setup described above, varying the number of flow blocks, hidden width, batch size, learning rate, and related hyperparameters.        

        During inference, galaxies retained by the \gpc{} are passed to the generative model, which samples observed quantities conditional on their intrinsic properties and local observing conditions. In this way, the generative model emulates the probabilistic mapping from intrinsic to measured galaxy properties learned from \balrog{}. The conditional autoregressive transformation, the normalization and permutation operations, and the stacked flow architecture are described in Appendix~\ref{subap:normalizing_flows}.
        The generative model uses intrinsic galaxy properties and observing conditions as conditioning variables. The conditioning vector consists of $10$ intrinsic galaxy features and $10$ observing-condition features. The flow generates $11$ observed quantities, including measured magnitudes, magnitude errors, signal-to-noise ratio, size ratio, size, and ellipticity components. The full list of input and output features is shown in Table~\ref{tab:input_output_features}.

        \begin{figure*}[htbp]
            \centering
            \includegraphics[width=.9\textwidth]{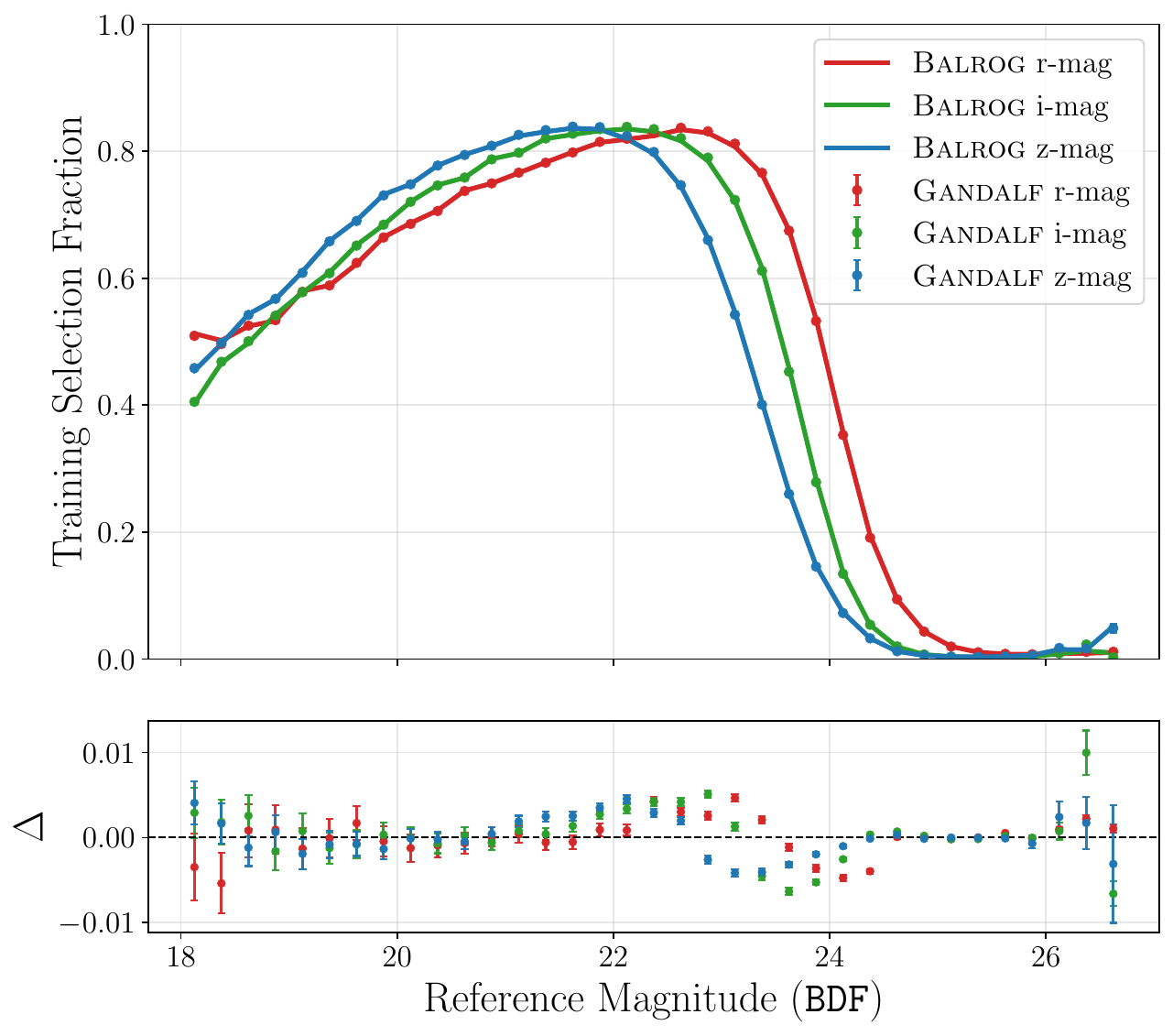}
            \caption{Training-selection fraction as a function of reference \texttt{BDF} magnitude for \balrog{} and \gpc{} in the $r$, $i$, and $z$ bands. The upper panel compares the magnitude-dependent training-selection fractions, while the lower panel shows the residual difference $(\Delta)$ between \gpc{} and \balrog{}. Overall, the \gpc{} has learned the selection function with a sub-percent-level bias.}
            \label{fig:selec_frac}
        \end{figure*}


\section{Results}
    \label{sec:results}
    In this section, we evaluate the performance of \gandalf{} by assessing how well its outputs match those produced by the \balrog{} injection pipeline. The analysis is structured around three key aspects:
    \begin{enumerate}
        \item \textbf{Does \gandalf{} reproduce the training selection function?:} We assess how accurately the \gpc{} reproduces the training selection function ($s_{\rm train}$) by comparing its predicted selected and non-selected samples with those obtained from the same selection function applied to the \balrog{} catalog. This includes evaluating the training-selection probability as a function of intrinsic galaxy properties and observing conditions.
        \item \textbf{How accurately does \gandalf{} emulate measured galaxy properties?:} We examine the ability of the \gnf{} to reproduce the distribution of observed photometric galaxy properties conditioned on observing conditions, using \balrog{} as a reference.
        \item \textbf{Does redshift calibration using \gandalf{} recover $n(z)$ consistent with \balrog{}?:} We derive redshift distributions with SOMPZ using samples of the emulated \gandalf{} catalog and compare these $n(z)$ distributions with those derived using samples from the \balrog{} catalog. This includes assessing the redshift distributions across tomographic bins and evaluating the consistency of the mean redshift within each bin as a summary statistic. We generate $100$ bootstrap realizations by resampling the test dataset with replacement, emulating a catalog with \gandalf{} for each realization, and deriving its $n(z)$ with SOMPZ. The scatter of the resulting \gandalf{} mean redshifts quantifies the uncertainty from the finite catalog sampling. We compare this distribution with the fixed \balrog{} result and its adopted redshift uncertainty interval. A difference between the mean \gandalf{} result and \balrog{} that exceeds the bootstrap scatter indicates a discrepancy beyond finite-sampling uncertainty.
    \end{enumerate}

    \begin{figure*}[htbp]
        \centering
        \includegraphics[width=.90\textwidth]{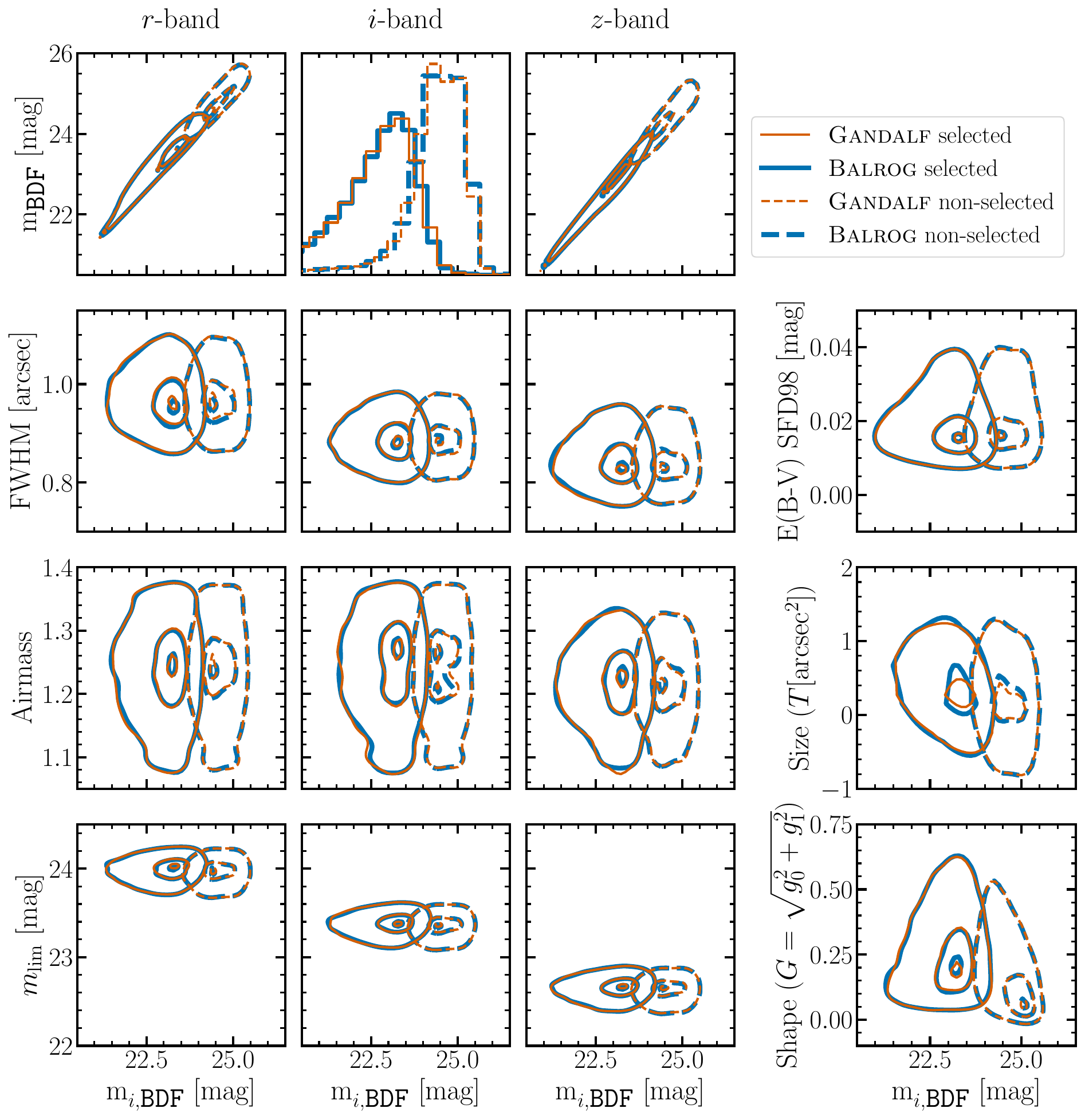}
        \caption{Comparison of multivariate property distributions for \gpc{} and \balrog{}, separated into selected ($s_{\rm train}=1$, solid lines) and non-selected ($s_{\rm train}=0$, dashed lines) objects. The figure is organized into four columns. The first three columns correspond, from left to right, to the $r$, $i$, and $z$ bands. In the top row, the $r$- and $z$-band panels show the corresponding true deep-field \texttt{BDF} magnitudes as a function of the true deep-field \texttt{BDF} $i$-band magnitude, while the central panel shows the one-dimensional distribution of the true $i$-band magnitude. The following three rows show the observing conditions FWHM, airmass, and limiting magnitude for the respective $r$, $i$, and $z$ bands. The fourth column shows the remaining properties: Galactic reddening $E(B-V)$ from SFD98, the intrinsic galaxy-size parameter $T$, and the shape amplitude $G=\sqrt{g_0^2+g_1^2}$. The shape amplitude is derived from the two fitted shape components as defined in Equation~\ref{eq:bdf_shape_amplitude}. Except for the one-dimensional $i$-band magnitude distribution, all quantities are shown as a function of the true deep-field \texttt{BDF} $i$-band magnitude. Orange and blue contours represent \gpc{} and \balrog{}, respectively.}
        \label{fig:multi_classf}
    \end{figure*}

    \subsection{Does \gandalf{} reproduce the training selection function?}
        \label{subsec:class_performance}
        
        We apply the \gpc{} to samples drawn with replacement from the test dataset, with the sample size chosen to match that of the \balrog{} catalog. This results in a catalog of approximately 21 million objects in total, including both training-selected and non-selected objects. The resulting training-selection fraction is $0.3330$, compared with $0.3335$ for \balrog{}.
        
        Figure~\ref{fig:selec_frac} compares the training-selection fraction as a function of reference \texttt{BDF} magnitude in the $r$, $i$, and $z$ bands. The upper panel shows the magnitude-dependent training selection fraction for \gpc{} and \balrog{}, while the lower panel shows the residual difference between the two estimates. The \gpc{} captures $s_{\rm train}$ in all three bands: the rise at bright-to-intermediate magnitudes, the high-efficiency plateau, and the rapid decline at the faint end are reproduced consistently. The residuals are generally confined to the percent level. The largest deviations occur in sparsely populated magnitude ranges, in particular at the bright end and at the extreme faint end, where the selection fraction is close to zero and small absolute differences become more visible.

        \begin{figure*}[htbp]
            \centering
            \includegraphics[width=.9\textwidth]{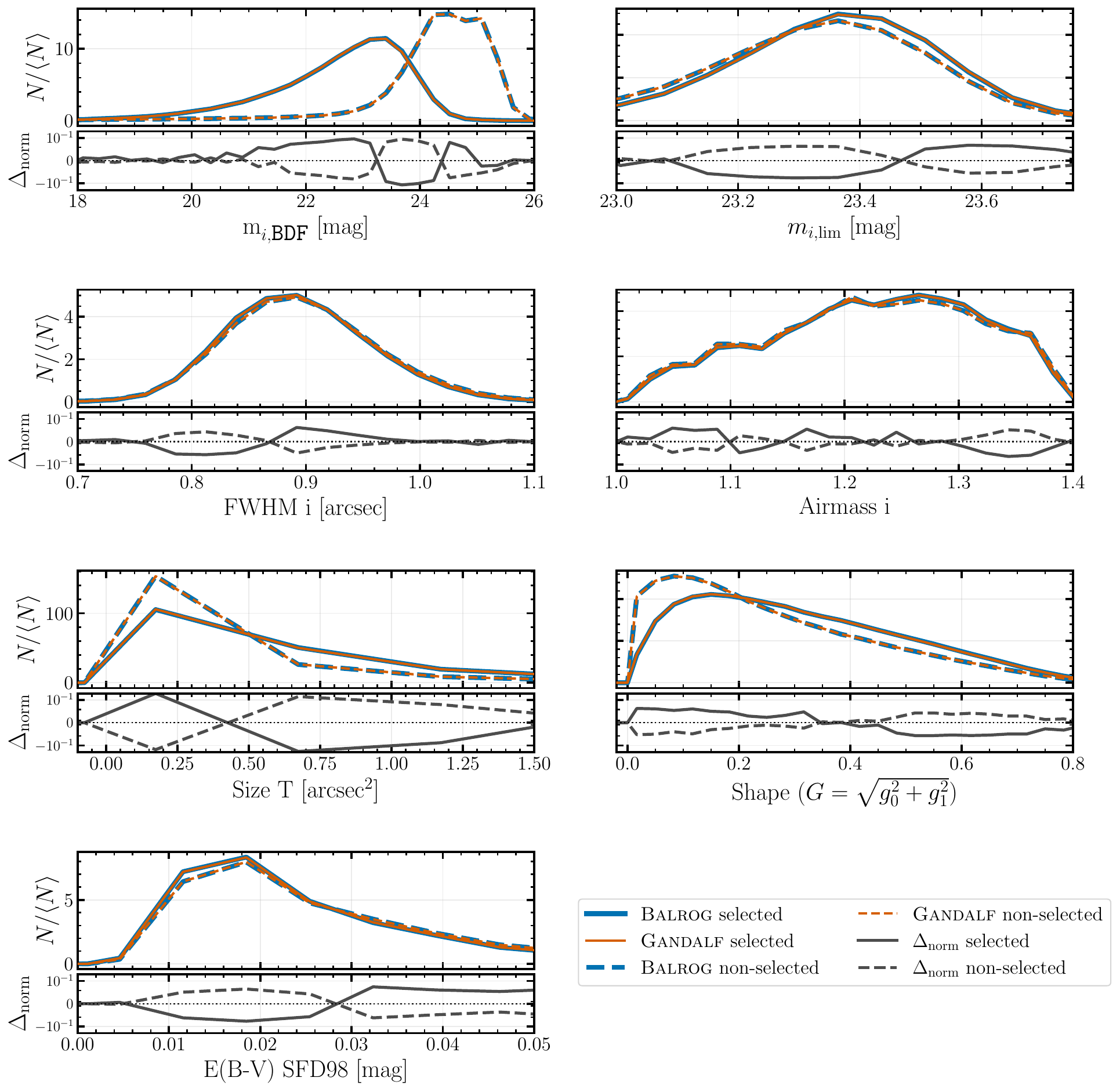}
            \caption{Comparison of normalized one-dimensional number-density distributions between \gpc{} and \balrog{} for selected ($s_{\rm train}=1$) and non-selected ($s_{\rm train}=0$) samples. The panels show the true deep-field \texttt{BDF} $i$-band magnitude, $i$-band limiting magnitude, $i$-band FWHM and airmass, intrinsic galaxy size, \texttt{BDF} shape amplitude, and Galactic reddening. For each quantity, the upper panel shows the normalized distribution, $N/\langle N\rangle$, while the lower panel shows the signed normalized difference, $\Delta_{\rm norm}$, between \gpc{} and \balrog{}. Orange and blue curves represent \gpc{} and \balrog{}, respectively. Solid curve indicate selected objects, while dashed curve indicate non-selected objects.}
            \label{fig:numb_dens}
        \end{figure*}

        \begin{figure*}[htbp]
            \centering
            \includegraphics[width=\textwidth]{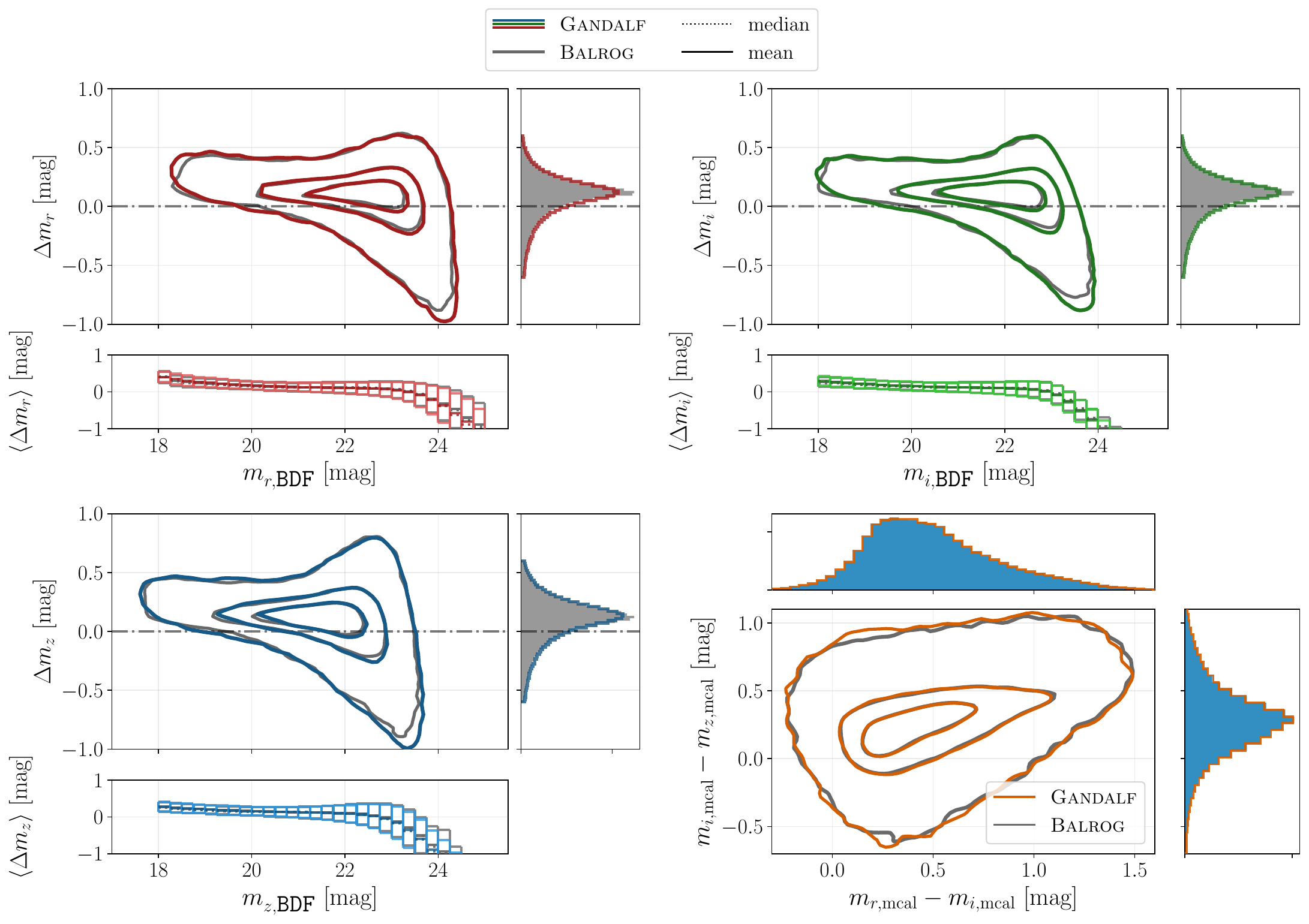}
            \caption{Comparison of magnitude-residual distributions between \gandalf{} and \balrog{} for the $r$, $i$, and $z$ bands. The figure is structured in four blocks with three panels each. The upper two and lower left blocks shows the object-level residual $\Delta m_b = m_{b,\mathrm{mcal}}-m_{b,\mathrm{\texttt{BDF}}}$ as a function of true magnitude $m_{b,\mathrm{\texttt{BDF}}}$, where $b\in\{r,i,z\}$. The contours compare the two-dimensional residual densities, while the right-hand panels show the marginalized residual distributions. The lower subpanels here show the binned mean and median residuals ($\langle\Delta m_b\rangle = \langle m_{b,\mathrm{mcal}} \rangle - \langle m_{b,\mathrm{\texttt{BDF}}} \rangle$, where $b\in\{r,i,z\}$) as a function of true magnitude. The lower right block compares the \metacalibration{} colour-colour distributions, with $m_r-m_i$ on the horizontal axis and $m_i-m_z$ on the vertical axis. Its upper and right-hand panels show the corresponding marginalized colour distributions.}
            \label{fig:mag_diff_dens}
        \end{figure*}

        Figure~\ref{fig:multi_classf} compares the selected and non-selected populations in the joint space of intrinsic galaxy properties and observing conditions. Overall, the selected and non-selected \gandalf{} populations agree well with their respective \balrog{} populations across the main high-density regions of the parameter space, including the concentration toward fainter magnitudes and regions of lower selection probability. Here again, differences are mainly visible in regions of very low probability density. This underlines that the \gpc{} reproduces the dominant selection trends, but does not perfectly capture all correlations and boundaries in low-density regions of the training selection function.
        
        A complementary one-dimensional comparison is shown in Figure~\ref{fig:numb_dens}. For each feature, we compare the normalized number-density distributions of training-selected and non-training-selected objects between \gandalf{} and \balrog{} in the $i$ band. The upper panel of each subplot shows the normalized density,
        
        \begin{equation}
            \frac{N}{\langle N \rangle},
        \end{equation}

        where $N$ is the number of objects in a histogram bin and $\langle N\rangle$ is the mean bin count over the displayed range for the corresponding sample. The lower panel shows the signed difference between the normalized \gandalf{} and \balrog{} distributions,

        \begin{equation}
            \Delta_{\rm norm}
            =
            \frac{N_{\gandalf{}}}{\langle N_{\gandalf{}}\rangle}
            -
            \frac{N_{\balrog{}}}{\langle N_{\balrog{}}\rangle}.
        \end{equation}
        
        Positive values indicate a higher normalized number density in \gandalf{}, while negative values indicate a higher normalized number density in \balrog{}. Overall, Figure~\ref{fig:numb_dens} shows that \gandalf{} accurately reproduces the feature distributions for both $s_{\rm train}=1$ and $s_{\rm train}=0$.

    \subsection{How accurately does \gandalf{} emulate measured galaxy properties?}
        \label{subsec:nf_performance}

        \begin{figure*}[htbp]
            \centering
            \includegraphics[width=.9\textwidth]{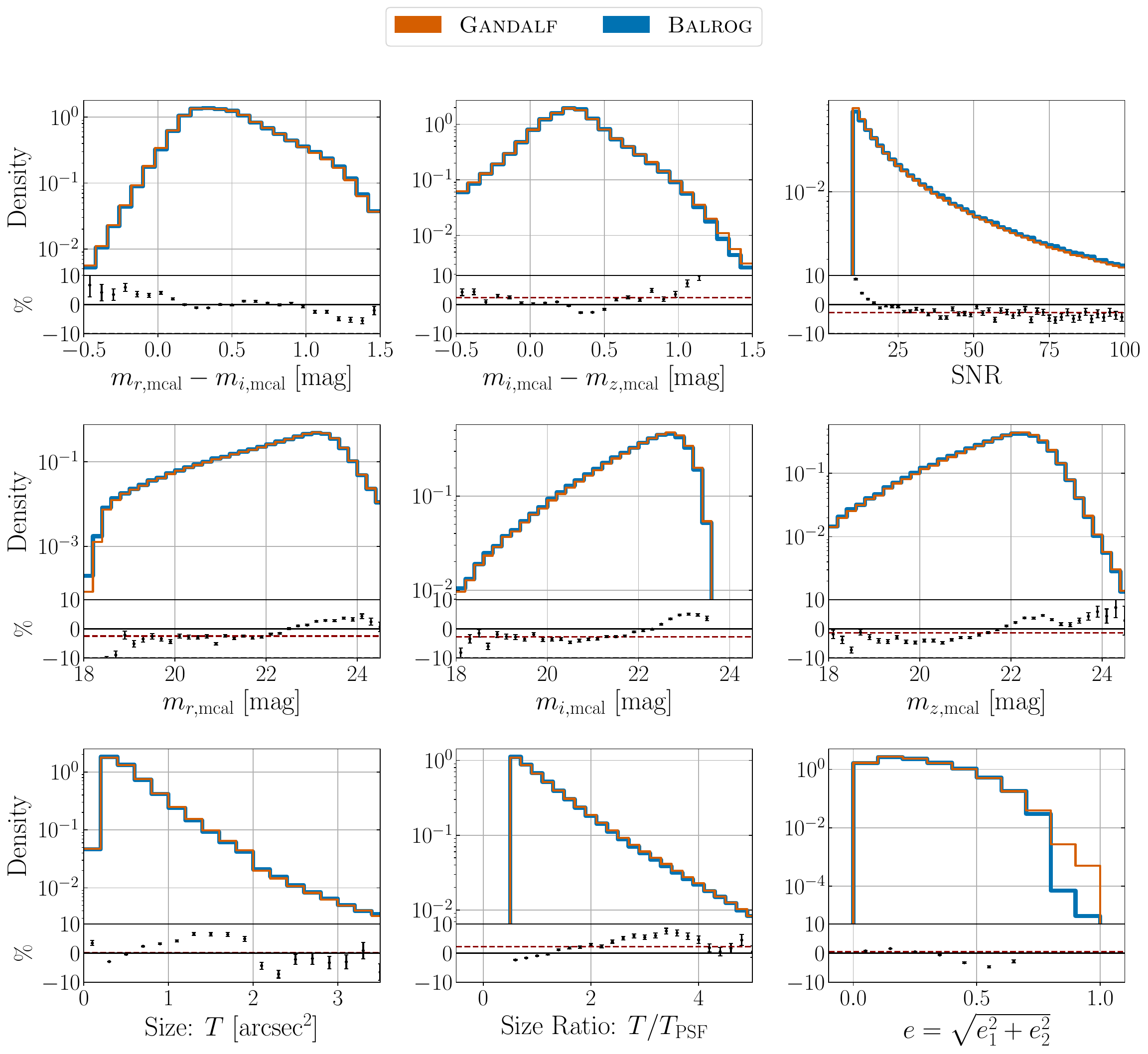}
            \caption{Comparison of \metacalibration{} property distributions between \gandalf{} and \balrog{}. From top left to bottom right, we display distributions of measured colors, signal-to-noise ratio, measured $r$, $i$, and $z$ magnitudes, size, size ratio, and shape amplitude. Upper subpanels show normalized density distributions and lower subpanels show relative percentage difference between the normalized bin fractions of \gandalf{} and \balrog{}, with error bars obtained by propagating the binomial uncertainties in each bin. }
            \label{fig:mcal_prob}
        \end{figure*}
        
        The \gnf{} is applied only to galaxies classified as $s_{\rm train}=1$ by the \gpc{} in the preceding classifier step. As a result, the quality of the emulated samples is not fully independent of the \gpc{} performance. We evaluate the \gnf{} after applying the \metacalibration{} cuts ($s_{\rm mcal}=1$) listed in Table~\ref{tab:gandalf_training_selection}.

        In Figure~\ref{fig:mag_diff_dens}, we compare the magnitude residuals,
        
        \begin{equation}
            \Delta m = m_{\mathrm{mcal}} - m_{\mathrm{\texttt{BDF}}},
        \end{equation}
        
        as a function of true \texttt{BDF} magnitude in the $r$, $i$, and $z$ bands. The \gnf{} reproduces the main residual structure seen in \balrog{}: the two-dimensional high-density regions, marginalized residual distributions, and magnitude-dependent mean and median trends agree closely over the intermediate magnitude range. Differences become more visible toward the faint end, where the distributions broaden and approach the sharp magnitude limits.

        The measured-property distributions in Figure~\ref{fig:mcal_prob} show generally close agreement, with the largest residuals occurring at low signal-to-noise, in size-related quantities, near color-distribution boundaries, and at large ellipticity amplitudes. Objects with $\lvert e\rvert>1$ above the binary-star rejection threshold, as defined in Table~\ref{tab:gandalf_training_selection}, constitute a fraction of $2\times10^{-5}$ of the generated catalog. Their presence indicates that the \gnf{} does not fully reproduce the joint relation between ellipticity, size, and magnitude near this sharp boundary. We do not expect this small number of contaminating objects with high ellipticity to affect our results.
        
        \begin{figure*}[t]
            \centering
            \includegraphics[width=.9\textwidth]{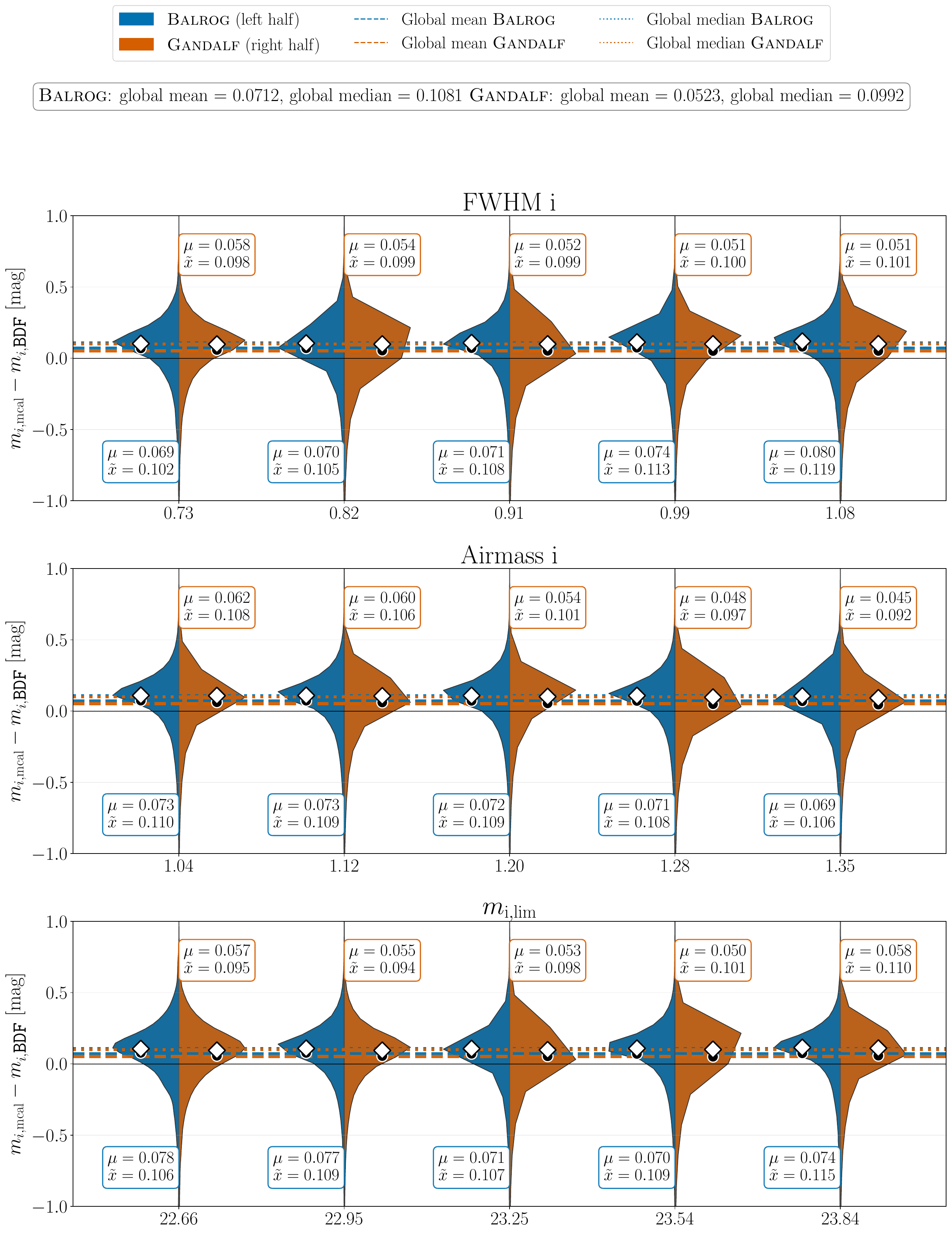}
            \caption{Split-violin comparison of $i$-band magnitude difference between \gandalf{} and \balrog{} for five bins in observing conditions. The difference is defined as $\Delta_m = m_{i, \mathrm{mcal}} - m_{i, \texttt{BDF}}$. The plots show the difference distributions in bins of $i$-band FWHM, airmass, and limiting magnitude, with \balrog{} shown on the left half and \gandalf{} on the right half of each violin. Dashed and dotted horizontal lines indicate the global mean and median difference, respectively, while the inset labels report the mean and median within each observing-condition quintile.}
            \label{fig:binning}
        \end{figure*}

        \begin{figure*}[t]
            \centering
            \includegraphics[width=.85\textwidth]{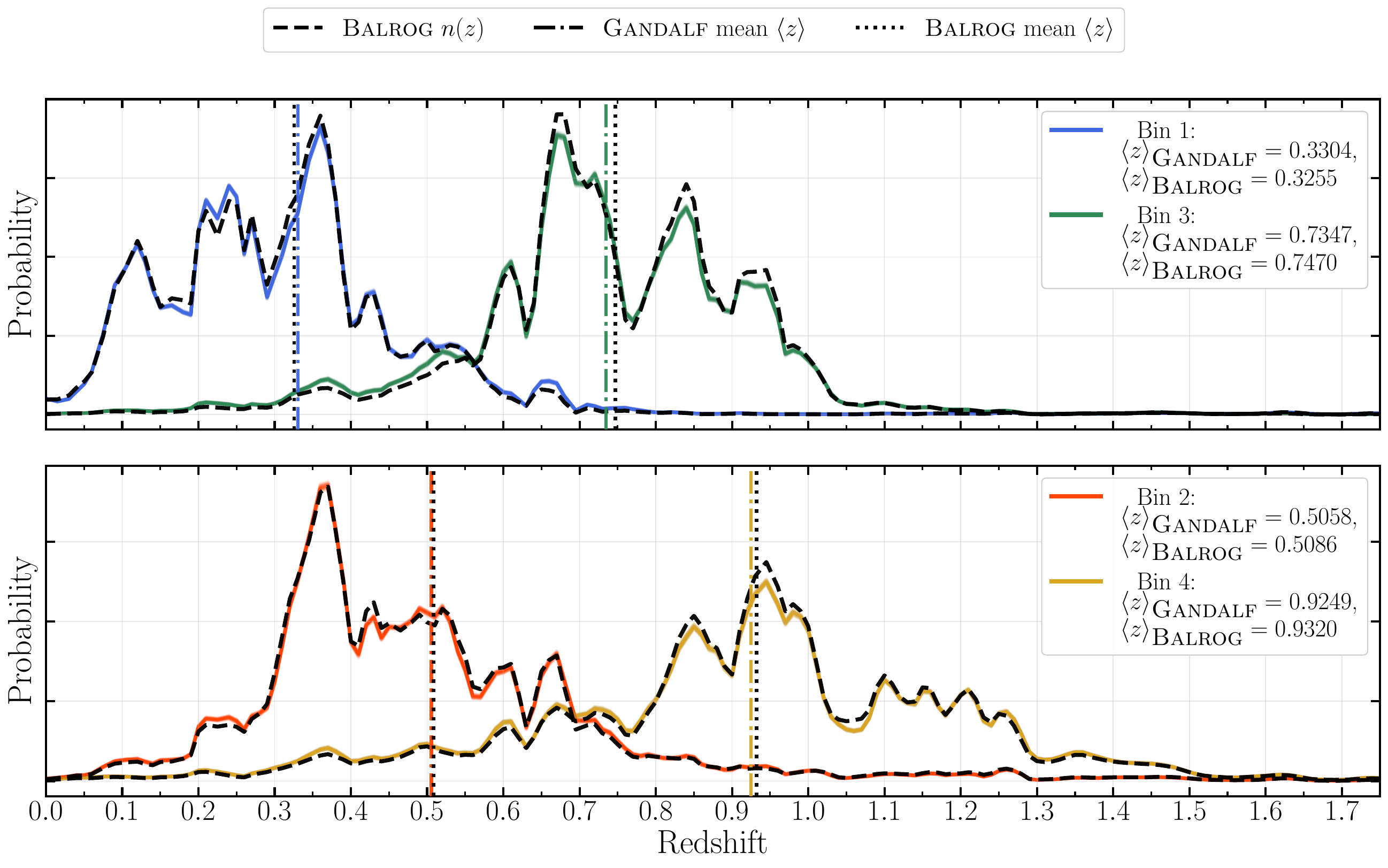}
            \caption{Comparison of redshift distributions, $n(z)$, for \gandalf{} and \balrog{} in four tomographic bins. Colored curves show the ensemble of \gandalf{} bootstrap realizations, while black dashed curves show the corresponding \balrog{} reference distributions. Vertical dash-dotted and dotted lines indicate the mean redshifts of the \gandalf{} bootstrap ensemble and \balrog{}, respectively. The $n(z)$ distributions shown here are smoothed with a Savitzky--Golay filter.}
            \label{fig:redshift}
        \end{figure*}
        
        Finally, Figure~\ref{fig:binning} examines whether the $i$-band magnitude residuals are reproduced as a function of observing conditions. The split-violin distribution shows that the \gnf{} reproduces the relative dependence of the $i$-band magnitude residuals on FWHM, airmass, and limiting magnitude. However, the \gandalf{} distributions have a slightly lower global mean and median than \balrog{}, and the same offset is visible in the local bin statistics.

    \subsection{Does redshift calibration using \gandalf{} recover $n(z)$ consistent with \balrog{}?}
        
        A central motivating application of \gandalf{} is to provide emulated measured galaxy properties for redshift calibration. This comparison is performed by assigning both the \balrog{} and the \gandalf{} samples to the four tomographic bins used for the weak-lensing source sample and performing redshift calibration using the same SOMPZ algorithm as in the original DES Y3 analyses \citep{Myles_2021}.

        Each galaxy is assigned to a Wide-SOM cell based on its measured wide-field photometry. We then use the fixed DES Y3 mapping from Wide-SOM cells to the four tomographic bins for both \balrog{} and \gandalf{}. Fixing this assignment ensures that we compare redshift distributions for the same wide-field source selection, rather than conflating transfer-function differences with changes in the definition of the samples constituting each bin. In the case of \gandalf{} we repeat this procedure, as mentioned above, using $100$ bootstrap realizations.

        For the SOMPZ pipeline to produce lensing-weighted redshift distributions, \metacalibration{} shape-measurement weights are required. In DES Y3, these weights are assigned to each galaxy, including the \balrog{} sample, using a lookup table based on \texttt{size\_ratio} and \texttt{snr}. We use this lookup-table approach for the \gandalf{} sample as well, instead of relying on directly emulated weights, to avoid artifacts from unreliable weight predictions in sparsely populated or extrapolated regions of the measured-property space. This ensures that each bootstrap realization is processed through a consistent weighting and SOMPZ pipeline.

        Figure~\ref{fig:redshift} compares the resulting \gandalf{} redshift distributions with the \balrog{} reference distributions. The main peaks and broad distributional structure are reproduced in all four tomographic bins. In general, \gandalf{} has good agreement between the mean redshift in all four bins, with the largest discrepancy occurring in bin 3 (see Table~\ref{tab:mean_redshifts})

        \begin{table}[h]
            \centering
            \caption{Mean redshifts of the tomographic bins for \gandalf{} and \balrog{}, and their differences.}
            \label{tab:mean_redshifts}
            \begin{tabular}{lrrrr}
                \hline
                & Bin 1 & Bin 2 & Bin 3 & Bin 4 \\
                \hline
                $\langle z \rangle_{\gandalf{}}$
                & 0.3304 & 0.5058 & 0.7347 & 0.9249 \\
                $\langle z \rangle_{\balrog{}}$
                & 0.3255 & 0.5086 & 0.7470 & 0.9320 \\
                $\Delta \langle z \rangle$
                & 0.0049 & $-0.0028$ & $-0.0123$ & $-0.0071$ \\
                \hline
            \end{tabular}
        \end{table}

        \begin{figure*}[t]
            \centering
            \includegraphics[width=.9\textwidth]{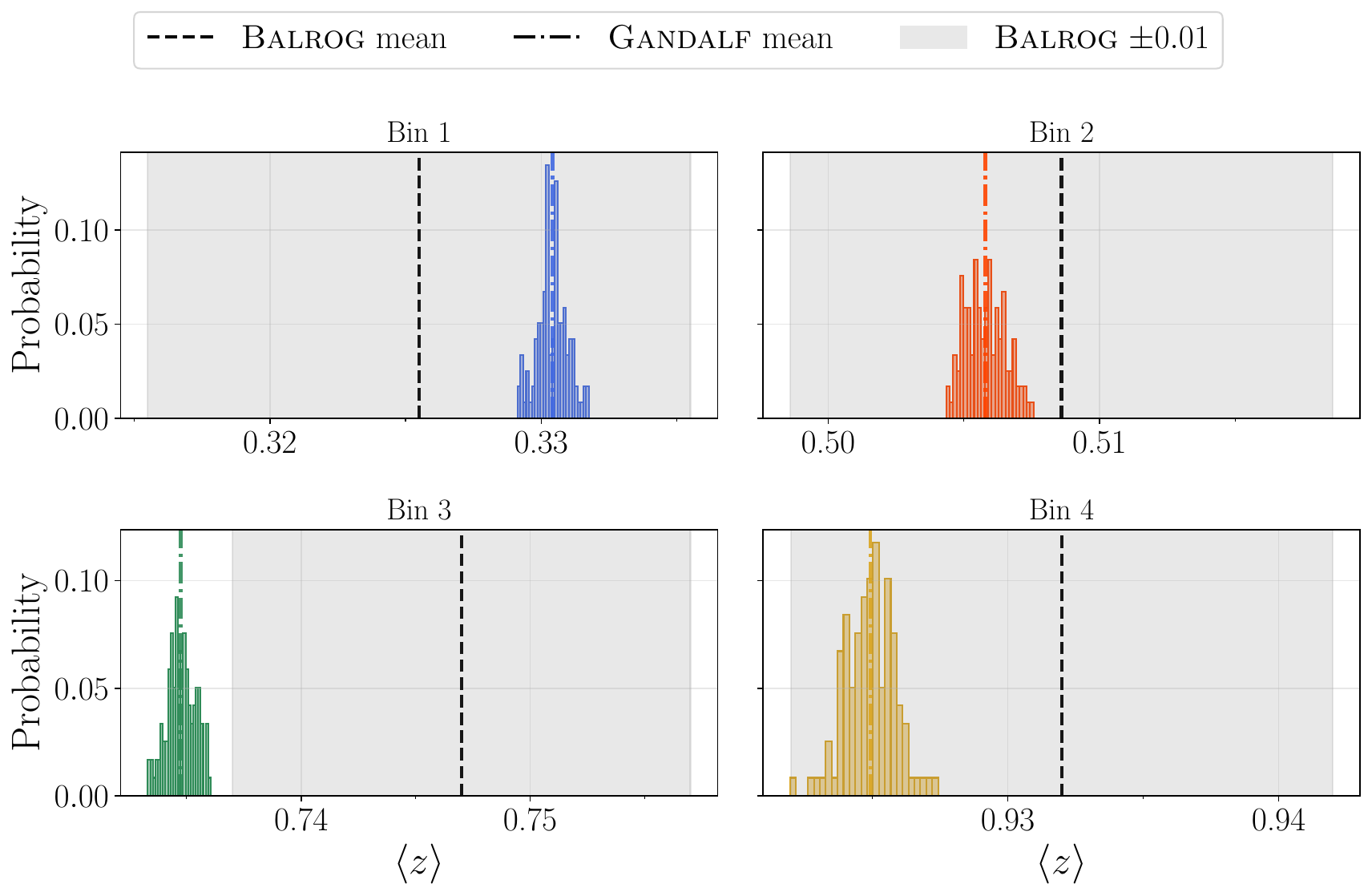}
            \caption{Distributions of the mean redshift $\langle z\rangle$ obtained from \gandalf{} bootstrap realizations for the four tomographic bins. The dashed vertical lines indicate the corresponding \balrog{} mean redshifts, while the dash-dotted lines show the mean of each \gandalf{} bootstrap distribution. The grey shaded regions denote the adopted reference uncertainty interval of $\pm 0.01$ around each \balrog{} mean redshift, indicating the approximate overall Stage-III redshift calibration uncertainty.}
            \label{fig:zmean_hist}
        \end{figure*}        
        
        Figure~\ref{fig:zmean_hist} shows that the mean-redshift offsets in bins 1, 2, and 4 lie within the adopted redshift uncertainty interval of \(\sigma_{\langle z \rangle}=0.01\). In bin 3, the offset is \(\Delta\langle z\rangle=-0.0123\), and the \gandalf{} bootstrap distribution lies outside the adopted interval. The bin-3 difference therefore cannot be explained by finite sampling of the transfer function alone.


\section{Discussion}
    \label{sec:discussion}

    The results demonstrate that \gandalf{} reproduces the dominant selection and measurement trends encoded by the \balrog{} catalog. The \gpc{} recovers the global training-selected fraction, with values of $0.3330$ for \gpc{} and $0.3335$ for \balrog{}, and captures the main feature-dependent selection trends. The \gnf{} reproduces the measured photometric distributions and their relative dependence on observing conditions across the well-populated parts of galaxy parameter space.

    The remaining differences are localized primarily in sparsely populated regions of that parameter space, distribution tails, and near sharp selection boundaries. These include the faint magnitude limits, sharply peaked size distributions, large ellipticity amplitudes, and the binary-star rejection boundary. Small shifts in these regions can produce comparatively large relative residuals even when the absolute number of affected objects is low.

    The SOMPZ application provides the most direct test of \gandalf{}. The broad redshift distributions are reproduced in all four tomographic bins. The offsets in bins 1, 2, and 4 lie within the adopted redshift uncertainty interval of $\sigma_{\langle z \rangle}=0.01$, whereas the bin-3 offset of $\Delta\langle z\rangle=-0.0123$ lies outside this interval. This demonstrates that localized differences in measured-property space can propagate coherently through SOMPZ and affect tomographic redshift estimates.

    We investigated the Wide-SOM cells with the largest differences in mean redshift between \gandalf{} and \balrog{} and examined their mean $r-i$ and $i-z$ colors. These cells do not show conspicuous color properties, indicating that this diagnostic does not reveal a simple color-based origin for the redshift offsets. Further improvements should focus on the modeling of sharp cuts and low-density tails, the separation of classifier and flow contributions to the residuals, the propagation of emulator discrepancies into cosmological parameter inference, and quantifying the contribution of randomness in the training procedure to the total uncertainty. Moreover, we leave tests of spatially dependent train-test data splits to future work. 

    The importance of controlling these effects is underscored by recent KiDS results \citep{wright2025kidslegacyredshiftdistributionscalibration}, where a revised treatment of source selection and redshift calibration produced a substantial shift in the inferred value of $S_8$. In this context, \gandalf{} provides a scalable complement to \balrog{}: it remains anchored to injection-based training data while enabling efficient generation of additional transfer-function samples for precision survey analyses, at a level of accuracy comparable to or better than the overall uncertainty of Stage-III redshift calibration.
    \newpage


\section{Conclusion}
    \label{sec:conclusion}
    
    We have presented \gandalf{}, a machine-learning-based emulator of the survey transfer function encoded by \balrog{}. The model combines a calibrated probabilistic classifier for the training selection function with a conditional normalizing flow for the emulation of measured galaxy properties. Applied within the SOMPZ redshift-calibration framework, \gandalf{} provides a data-driven route to propagate selection and measurement effects into tomographic redshift distributions.
    
    The emulator reproduces the dominant behavior of the \balrog{} catalog. The main limitation of the current implementation is the presence of localized residuals in low-density regions, distribution tails, and near sharp selection boundaries. These residuals are small compared to the overall agreement, but can still affect redshift calibration at the accuracy level required for future analysis. The clearest example here is the third tomographic bin, where \gandalf{} predicts a mean redshift lower than the \balrog{} value at approximately the level of present overall calibration errors.
    
    Future work should therefore focus on identifying the measured-property regions responsible for the remaining tomographic redshift offsets, improving the modeling of sharp cuts and low-density tails, and propagating emulator residuals into cosmological parameter inference. With these refinements, \gandalf{} offers a promising and computationally efficient path toward survey-transfer-function emulation for weak-lensing analyses in upcoming surveys.


\section*{Acknowledgments}
All authors contributed to this paper and/or carried out infrastructure work that made this analysis possible. PG performed most analysis and manuscript preparation. JM conducted project supervision, analysis interpretation, and manuscript preparation. DG conducted project conceptualization, project supervision, analysis interpretation, and manuscript review. SE constructed the catalogs used in this work and contributed to manuscript review. SE, LT, and SF contributed to analysis interpretation. The remaining authors have made contributions to this paper that include, but are not limited to, the construction of DECam and other aspects of collecting the data; data processing and calibration; catalog creation; developing broadly used methods, codes, and simulations; running the pipelines and validation tests; and promoting the science analysis. 

This paper has gone through internal review by the DES collaboration.

Support for this work was provided by The Brinson
Foundation through a Brinson Prize Fellowship grant. Funded in part by the Deutsche Forschungsgemeinschaft (DFG, German Research Foundation) under Germany's Excellence Strategy – EXC-2094/2 – 390783311. JM, DG, SE, and LT acknowledge support from the Bavaria California Technology Center (BaCaTeC).

Funding for the DES Projects has been provided by the U.S. Department of Energy, the U.S. National Science Foundation, the Ministry of Science and Education of Spain,
the Science and Technology Facilities Council of the United Kingdom, the Higher Education Funding Council for England, the National Center for Supercomputing
Applications at the University of Illinois at Urbana-Champaign, the Kavli Institute of Cosmological Physics at the University of Chicago,
the Center for Cosmology and Astro-Particle Physics at the Ohio State University,
the Mitchell Institute for Fundamental Physics and Astronomy at Texas A\&M University, Financiadora de Estudos e Projetos,
Funda{\c c}{\~a}o Carlos Chagas Filho de Amparo {\`a} Pesquisa do Estado do Rio de Janeiro, Conselho Nacional de Desenvolvimento Cient{\'i}fico e Tecnol{\'o}gico and
the Minist{\'e}rio da Ci{\^e}ncia, Tecnologia e Inova{\c c}{\~a}o, the Deutsche Forschungsgemeinschaft and the Collaborating Institutions in the Dark Energy Survey.

The Collaborating Institutions are Argonne National Laboratory, the University of California at Santa Cruz, the University of Cambridge, Centro de Investigaciones Energ{\'e}ticas,
Medioambientales y Tecnol{\'o}gicas-Madrid, the University of Chicago, University College London, the DES-Brazil Consortium, the University of Edinburgh,
the Eidgen{\"o}ssische Technische Hochschule (ETH) Z{\"u}rich,
Fermi National Accelerator Laboratory, the University of Illinois at Urbana-Champaign, the Institut de Ci{\`e}ncies de l'Espai (IEEC/CSIC),
the Institut de F{\'i}sica d'Altes Energies, Lawrence Berkeley National Laboratory, the Ludwig-Maximilians Universit{\"a}t M{\"u}nchen and the associated Excellence Cluster Universe,
the University of Michigan, NSF NOIRLab, the University of Nottingham, The Ohio State University, the University of Pennsylvania, the University of Portsmouth,
SLAC National Accelerator Laboratory, Stanford University, the University of Sussex, Texas A\&M University, and the OzDES Membership Consortium.

Based in part on observations at NSF Cerro Tololo Inter-American Observatory at NSF NOIRLab (NOIRLab Prop. ID 2012B-0001; PI: J. Frieman), which is managed by the Association of Universities for Research in Astronomy (AURA) under a cooperative agreement with the National Science Foundation.

The DES data management system is supported by the National Science Foundation under Grant Numbers AST-1138766 and AST-1536171.
Data access is enabled by Jetstream2 and OSN at Indiana University through allocation PHY240006: Dark Energy Survey from the Advanced Cyberinfrastructure Coordination Ecosystem: Services and Support (ACCESS) program, which is supported by U.S. National Science Foundation grants 2138259, 2138286, 2138307, 2137603, and 2138296.
The DES participants from Spanish institutions are partially supported by MICINN under grants PID2021-123012, PID2021-128989 PID2022-141079, SEV-2016-0588, CEX2020-001058-M and CEX2020-001007-S, some of which include ERDF funds from the European Union. IFAE is partially funded by the CERCA program of the Generalitat de Catalunya.

We  acknowledge support from the Brazilian Instituto Nacional de Ci\^encia
e Tecnologia (INCT) do e-Universo (CNPq grant 465376/2014-2).

This document was prepared by the DES Collaboration using the resources of the Fermi National Accelerator Laboratory (Fermilab), a U.S. Department of Energy, Office of Science, Office of High Energy Physics HEP User Facility. Fermilab is managed by Fermi Forward Discovery Group, LLC, acting under Contract No. 89243024CSC000002.

This project used public archival data from the Dark Energy Survey (DES). Funding for the DES Projects has been provided by the U.S. Department of Energy, the U.S. National Science Foundation, the Ministry of Science and Education of Spain, the Science and Technology FacilitiesCouncil of the United Kingdom, the Higher Education Funding Council for England, the National Center for Supercomputing Applications at the University of Illinois at Urbana-Champaign, the Kavli Institute of Cosmological Physics at the University of Chicago, the Center for Cosmology and Astro-Particle Physics at the Ohio State University, the Mitchell Institute for Fundamental Physics and Astronomy at Texas A\&M University, Financiadora de Estudos e Projetos, Funda{\c c}{\~a}o Carlos Chagas Filho de Amparo {\`a} Pesquisa do Estado do Rio de Janeiro, Conselho Nacional de Desenvolvimento Cient{\'i}fico e Tecnol{\'o}gico and the Minist{\'e}rio da Ci{\^e}ncia, Tecnologia e Inova{\c c}{\~a}o, the Deutsche Forschungsgemeinschaft, and the Collaborating Institutions in the Dark Energy Survey.

The Collaborating Institutions are Argonne National Laboratory, the University of California at Santa Cruz, the University of Cambridge, Centro de Investigaciones Energ{\'e}ticas, Medioambientales y Tecnol{\'o}gicas-Madrid, the University of Chicago, University College London, the DES-Brazil Consortium, the University of Edinburgh, the Eidgen{\"o}ssische Technische Hochschule (ETH) Z{\"u}rich,  Fermi National Accelerator Laboratory, the University of Illinois at Urbana-Champaign, the Institut de Ci{\`e}ncies de l'Espai (IEEC/CSIC), the Institut de F{\'i}sica d'Altes Energies, Lawrence Berkeley National Laboratory, the Ludwig-Maximilians Universit{\"a}t M{\"u}nchen and the associated Excellence Cluster Universe, the University of Michigan, the National Optical Astronomy Observatory, the University of Nottingham, The Ohio State University, the OzDES Membership Consortium, the University of Pennsylvania, the University of Portsmouth, SLAC National Accelerator Laboratory, Stanford University, the University of Sussex, and Texas A\&M University.

Based in part on observations at Cerro Tololo Inter-American Observatory, National Optical Astronomy Observatory, which is operated by the Association of Universities for Research in Astronomy (AURA) under a cooperative agreement with the National Science Foundation.

\bibliographystyle{aasjournal}
\bibliography{references}

\appendix


\section{Data Preparation}
    \label{ap:training_data}
    Starting from the DES Y3 \balrog{} injection samples, we combine DES Y3 deep-field truth-level galaxy properties, \balrog{} detection information, measured shear \metacalibration{} quantities, and observing-condition values evaluated at the injected sky positions. The probabilistic classifier uses injected objects from the training split to learn the selection probability as a function of intrinsic galaxy properties and observing conditions. The conditional normalizing flow uses the corresponding subset of training-selected objects to learn the conditional distribution of measured galaxy properties.

    \subsection{Catalog Construction}
        \label{subap:catalog_construction}
    
        The initial dataset is obtained by merging the \balrog{} detection catalog~\footnote{\nolinkurl{balrog_detection_catalog_sof_y3-merged_v1.2.fits}} with the corresponding \metacalibration{} measurements~\footnote{\nolinkurl{balrog_mcal_stack-y3v02-0-riz-noNB-mcal_y3-merged_v1.2.h5}} using the unique injection identifier \texttt{bal\_id}. This preserves both detected and undetected injections.
    
        The merged catalog is then augmented with intrinsic galaxy properties from the DES deep-field catalog~\footnote{\nolinkurl{deep\_ugriz.mof02\_sn.jhk.ff04\_c.jhk.ff02\_052020\_realerrors\_May20calib.pkl}}. We additionally assign the local observing-condition values to each injection based on its sky position. For this purpose, the injected coordinates are mapped to HEALPix pixels with \texttt{NSIDE}$=4096$, corresponding to an effective angular resolution of approximately $0.86\,\mathrm{arcmin}$. The resulting catalog contains, for each injection, the intrinsic galaxy properties, local survey conditions, detection information, and, where available, measured wide-field quantities.
    
        Before further processing, we define the scalar shape-amplitude feature
        \begin{equation}
            \label{eq:bdf_shape_amplitude}
            \texttt{BDF\_G}
            =
            \sqrt{\texttt{BDF\_G\_0}^2 + \texttt{BDF\_G\_1}^2},
        \end{equation}
        which replaces the two individual deep-field shape components as an input feature.
    
    \subsection{Derived Photometric Quantities}
        \label{subap:derived_photometric_quantities}
    
        Several photometric quantities used by \gandalf{} are derived from the merged catalog before applying the final training cuts. For the intrinsic deep-field properties, calibrated and dereddened fluxes and flux errors are converted into magnitudes and magnitude errors. In addition, color features are constructed from the resulting magnitudes.
    
        The same procedure is applied to the measured \metacalibration{} fluxes in the \texttt{r}, \texttt{i}, and \texttt{z} bands, yielding measured magnitudes, magnitude errors, and colors for detected objects. These derived quantities define the photometric input and output features used by the classifier and the conditional normalizing flow, respectively.
    
    \subsection{Selection Cuts}
        \label{subap:selection_cuts}

        Before the catalog can be used to train the networks, appropriate selection cuts must be defined. Normalizing flows can have difficulties learning disjoint distributions, such as those caused by default values, as well as distributions with sharp boundaries or long tails. It is therefore useful to choose the training-selection cuts, $s_{\rm train}$, accordingly. All applied cuts are listed in Table~\ref{tab:gandalf_training_selection} in Section~\ref{sec:data}. However, these cuts should not affect the \metacalibration{} selection defined by \citet{Gatti_2021} for weak-lensing source galaxies. The training-selection cuts must therefore be broader than the final $s_{\rm mcal}=1$ selection.

        The training-selection cuts apply only to the measured galaxy properties and are therefore directly relevant to the training of the normalizing flow. However, in the final pipeline, the objects passed to the normalizing flow are selected directly by the classifier. We therefore do not train the classifier to predict detection alone. The detection flag, $d=1$, is provided directly by the \balrog{} detection catalog. Instead, the classifier is trained directly on the binary label $s_{\rm train}\in\{0,1\}$. It therefore learns the probability that an object passes the training-selection cuts and enters the dataset,
        \begin{equation}
            p(s_{\rm train}=1).
        \end{equation}
         
        We first define the parent sample $S_{\rm galaxy}$ by applying the survey-footprint, foreground, bad-region, and injection-matching requirements to the full merged catalog. These requirements define the geometry, masking, and matching of the parent sample. They do not determine whether an injection was detected, $d=1$.

        We then apply the training cuts to the normalizing-flow training dataset and add a \texttt{training\_selected} flag to the classifier dataset. Table~\ref{tab:gandalf_training_cuts} lists a brief explanation of defined cuts.

        \begin{table*}[htbp]
            \centering
            \caption{Brief description of applied cuts}
            \label{tab:gandalf_training_cuts}
            \renewcommand{\arraystretch}{1.2}
            \setlength{\tabcolsep}{5pt}
            \begin{tabularx}{\textwidth}{>{\raggedright\arraybackslash}p{0.39\textwidth}>{\raggedright\arraybackslash}X}
                \hline
                Property & Description \\
                \hline
                Foreground: \texttt{flags\_foreground} $= 0$ & Excludes regions affected by astrophysical foregrounds that can compromise photometry or obscure extragalactic sources. \\
                Bad regions: \texttt{flags\_badregions} $< 2$ & Excludes regions affected by processing or data-quality issues. \\
                Footprint: \texttt{flags\_footprint} $= 1$ & Retains objects within the Y3 GOLD footprint with sufficient multi-band coverage. \\
                Injection match: \texttt{match\_flag\_1.5\_asec} $< 2$ & Removes ambiguous matches where a brighter pre-existing GOLD source lies within $1.5$ arcsec of the injection. \\
                Galaxy: \texttt{extended\_class\_sof} $\geq 2$ & Retains objects classified as galaxies. \\
                Gold: \texttt{flags\_gold} $< 2$ & Excludes objects with severe GOLD processing flags. \\
                S/N: $1 < \mathrm{S/N} < 2000$ & Removes poorly constrained measurements and extreme signal-to-noise values. \\
                Size Ratio: \texttt{size\_ratio} $> 0.1$ & Removes nearly unresolved objects and pathological size measurements. \\
                Size $T$ [$\mathrm{arcsec}^2$]: $T < 20$ & Limits the extended tail of the fitted galaxy-size distribution. \\
                Additional shear cut: $\neg (T > 2 \ \mathrm{and}\ \mathrm{S/N} < 30)$ & Removes large, low-S/N objects that are predominantly blends and may introduce biases. \\
                $i$-band magnitude: $16 < i < 30$ & Defines a broad range in measured $i$-band magnitude. \\
                $r,z$-band magnitudes: $13 < r,z < 32$ & Removes extreme or default-valued $r$- and $z$-band magnitudes. \\
                $r-i$ color: $-3.5 < r-i < 6$ & Removes extreme values from the measured $r-i$ color distribution. \\
                $z-i$ color: $-6 < z-i < 3.5$ & Removes extreme values from the measured $z-i$ color distribution. \\
                Binary-star-like objects: $\sqrt{e_1^2+e_2^2}>0.8$ and $\log_{10}(T)<(23.5-m_r)/2.5$ & Removes likely binary-star contaminants. \\
                \hline
            \end{tabularx}
        \end{table*}
        During inference, the classifier predicts this probability $p_{\boldsymbol{\omega}}(s_{\rm train}=1\mid\boldsymbol{x},\boldsymbol{\Theta})$ for each object. A binary selection outcome is then sampled from the corresponding Bernoulli distribution, and the selected objects are passed to the normalizing flow.
    
    \subsection{Feature Transformations and Scaling}
        \label{subap:feature_transformations_scaling}
    
        Before training, the selected features are transformed and scaled separately for the classifier and the normalizing flow. For the normalizing flow, the measured magnitude-error features,
        \begin{equation}
            \texttt{unsheared/mag\_err}_{r,i,z},
        \end{equation}
        are transformed using $\log_{10}$. This reduces the dynamic range of the magnitude uncertainties and improves numerical stability during flow training.
    
        All selected classifier and flow features are then standardized using a standard scaling transformation applied to each feature,
        \begin{equation}
            x' = \frac{x - \mu}{\sigma},
        \end{equation}
        where $\mu$ and $\sigma$ are the mean and standard deviation estimated from the corresponding training data. The scalers are fitted separately for the classifier and normalizing-flow datasets and are stored for later application during validation, testing, and catalog generation.
    
        \subsection{Train--Validation--Test Split}
            \label{subap:data_split}
        
            The classifier dataset is randomly split into training, validation, and test sets containing 35, 15, and 50 per cent of the data, respectively. The validation set is used for model selection and hyperparameter tuning, while the test set is reserved for final evaluation and for generating independent \gandalf{} samples. We use a comparatively large test fraction because the downstream SOMPZ analysis requires a large set of injections not used during training from which \gandalf{} catalogs can be generated. Empirically, the 35 per cent training split was sufficient to train both network components without measurable improvement from using a larger training fraction.
        
            To keep the data split consistent between the classifier and the normalizing flow, we first assign each injected object to the training, validation, or test set using its unique \texttt{bal\_id}. The same split assignment is then used for both model components. For the normalizing flow, each split is restricted to the objects with $s_{\rm train}=1$. This ensures that the final test-set evaluation uses injections whose \texttt{bal\_id} values were not used to train either component of \gandalf{}.


\section{Neural Network Details}
    \label{ap:network}

    This appendix provides technical details of the two neural-network components used by \gandalf{}. Machine-learning methods are now widely used in cosmology, including probabilistic modeling of galaxy catalogs, normalizing flows for cosmological fields, and field-level or simulation-based inference \citep{crenshaw2024probabilisticforwardmodelinggalaxy, rouhiainen2021normalizingflowsrandomfields, Nayak_2024, homer2024simulationbasedinferencedodelsonschneidereffect}. In this work, we use neural networks for a narrower task: emulating the \balrog{} mapping from intrinsic deep-field galaxy properties and observing conditions to selected and measured wide-field samples.

    The main text describes the role of these networks in the analysis. Here we summarize the classifier architecture, probability calibration, and the conditional normalizing-flow model used to generate measured galaxy properties.

    \begin{figure}[htbp]
        \centering
        \includegraphics[width=\textwidth, trim=500 10 500 10, clip]{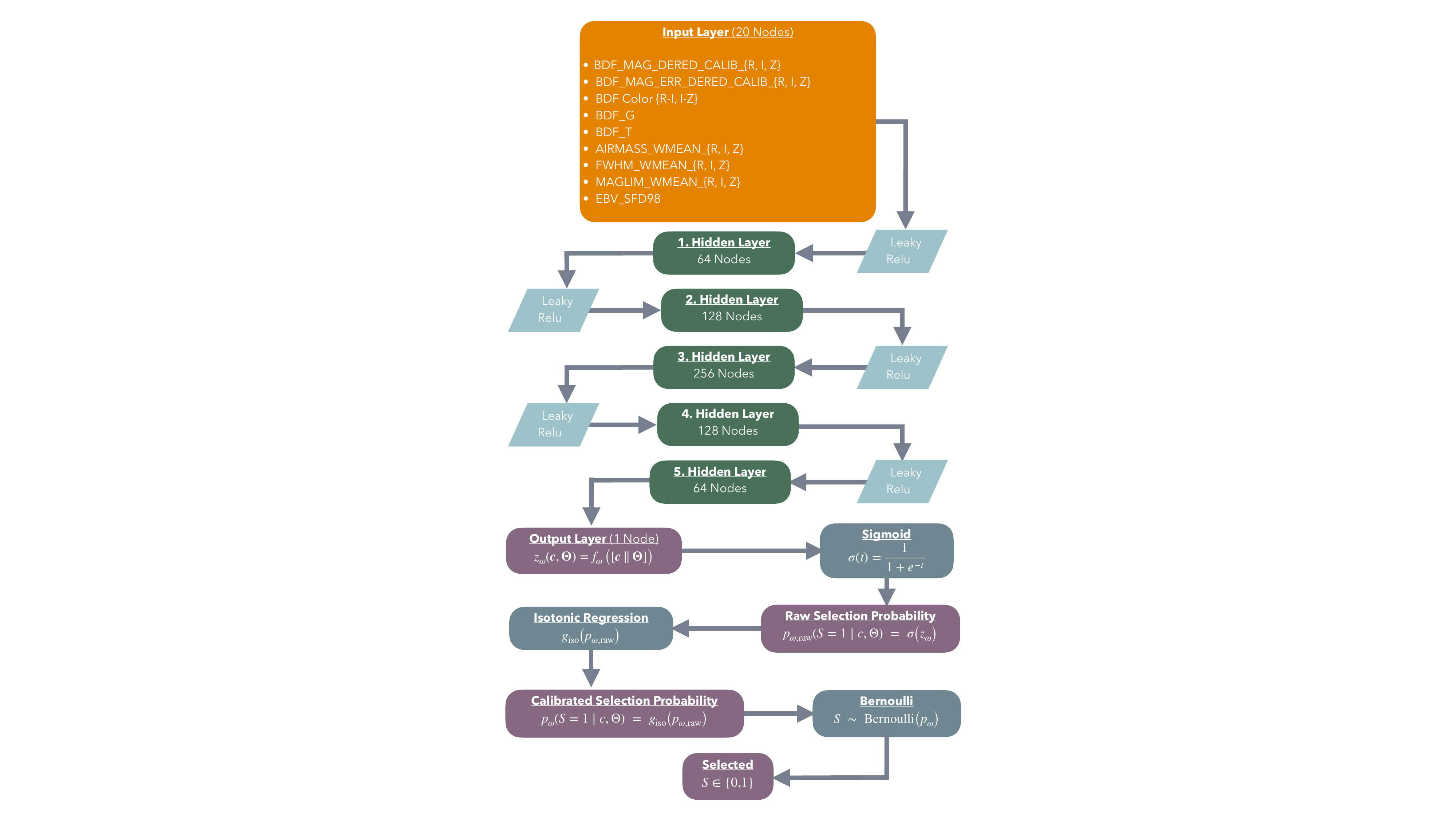}
        \caption{Schematic architecture of the \gandalf{} probabilistic classifier. The input layer combines intrinsic deep-field galaxy properties and observing-condition quantities. These features are passed through a feed-forward MLP with hidden layers of 64, 128, 256, 128, and 64 nodes. The network outputs a scalar logit $z_{\boldsymbol{\omega}}(\boldsymbol{c},\boldsymbol{\Theta})$, which is transformed into a raw selection probability using a sigmoid function and then calibrated with isotonic regression. During catalog generation, the calibrated probability is used as the success probability of a Bernoulli draw.}
        \label{fig:classifier_architecture}
    \end{figure}

    \subsection{Probabilistic Classifier}
        \label{subap:probabilistic_classifier}

        The probabilistic classifier is implemented as a feed-forward multi-layer perceptron (MLP) with fully connected hidden layers. It is trained to predict the binary inclusion label $s_{\rm train}$, which indicates whether an injected object passes the \gandalf{} training selection. The network takes as input the intrinsic galaxy properties $\boldsymbol{c}$ and the observing conditions $\boldsymbol{\Theta}$ and returns a single scalar logit,
        \begin{equation}
            z_{\boldsymbol{\omega}}(\boldsymbol{c}, \boldsymbol{\Theta}) .
        \end{equation}
        This logit is mapped to an uncalibrated selection probability using a sigmoid transformation,
        \begin{equation}
                p_{\boldsymbol{\omega},\mathrm{raw}}(s_{\rm train}=1 \mid \boldsymbol{c}, \boldsymbol{\Theta})
                =
                \sigma\!\left(z_{\boldsymbol{\omega}}(\boldsymbol{c}, \boldsymbol{\Theta})\right),
        \end{equation}
        where $\boldsymbol{\omega}$ denotes the learned weights and biases of the classifier.

        The classifier architecture is summarized schematically in Figure~\ref{fig:classifier_architecture}. The network is trained with a binary cross-entropy objective. Since the raw output of a neural-network classifier is not necessarily calibrated as a probability, we apply a post-hoc calibration step after training. This calibration improves the probabilistic interpretation of the classifier output, which is important because the classifier is used stochastically during catalog generation rather than only as a hard classification rule.

        In the implementation used for this work, the calibration function is obtained using isotonic regression, a non-parametric monotonic mapping fitted on the validation set \citep{Zadrozny_2002, NiculescuMizil_2005}. The calibrated probability is
        \begin{equation}
                p_{\boldsymbol{\omega}}(s_{\rm train}=1 \mid \boldsymbol{c}, \boldsymbol{\Theta})
                =
                g_{\mathrm{iso}}\!\left[p_{\boldsymbol{\omega},\mathrm{raw}}(s_{\rm train}=1 \mid \boldsymbol{c}, \boldsymbol{\Theta})\right],
        \end{equation}
        where $g_{\mathrm{iso}}$ denotes the isotonic calibration function. For a general discussion of calibration methods, see \citet{Silva_Filho_2023}.

        The calibrated probability is the quantity used during inference. For each simulated galaxy, a Bernoulli draw with success probability $p_{\boldsymbol{\omega}}$ determines whether the object is retained in the \gandalf{} sample. This stochastic selection step allows the emulator to reproduce the probabilistic nature of the \balrog{} training selection.

        \begin{figure}[h]
            \centering
            \includegraphics[width=\textwidth, trim=300 10 300 10, clip]{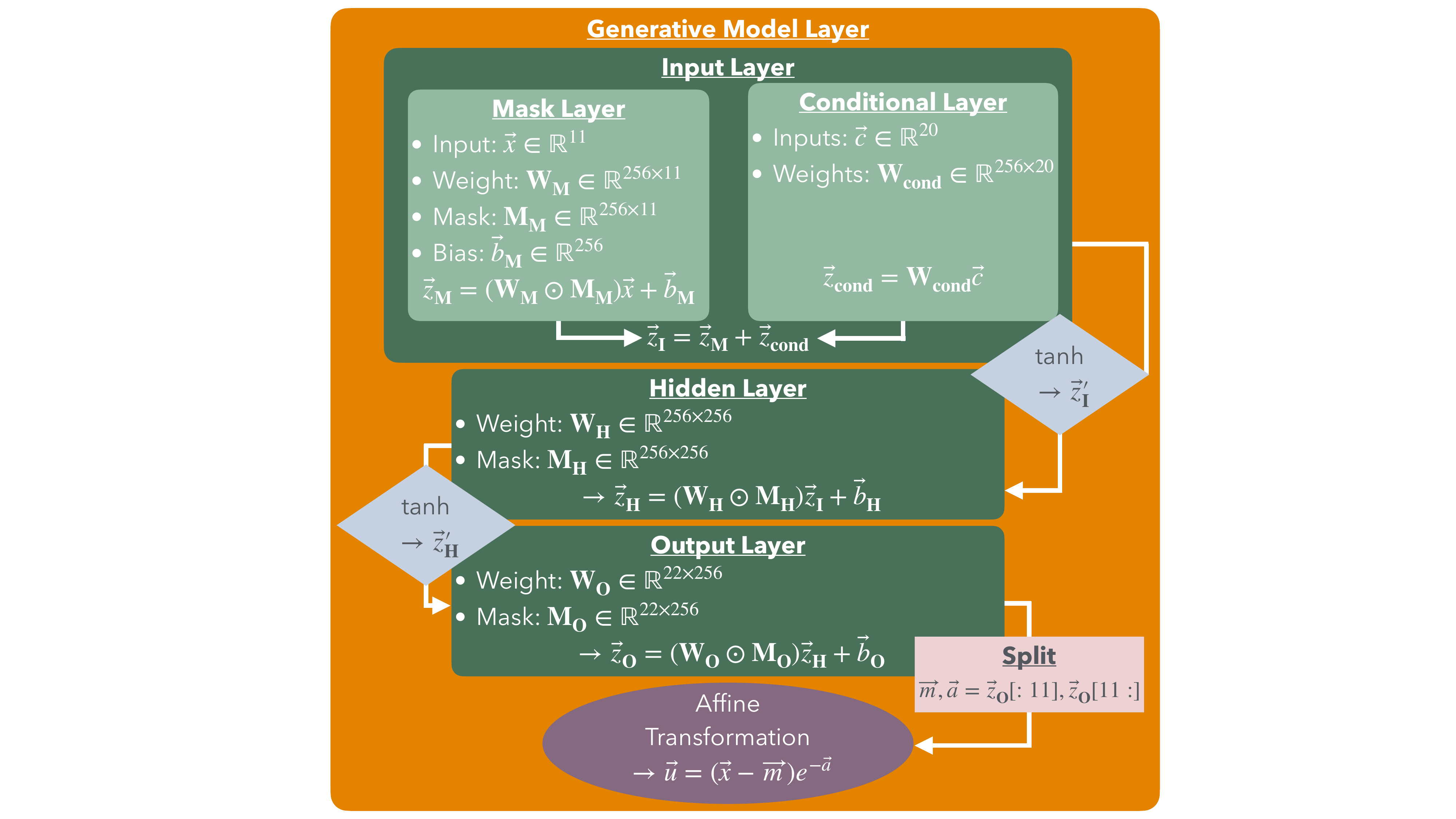}
            \caption{Schematic of one conditional masked autoregressive layer used in the \gandalf{} normalizing flow. The current flow state is passed through a masked linear transformation, while the conditioning vector, containing intrinsic galaxy properties and observing conditions, is passed through a separate conditional linear layer. The two contributions are added before the masked hidden and output layers. The output is split into shift and scale parameters, $\vec{m}$ and $\vec{a}$, which define the affine transformation applied by the flow layer.}
            \label{fig:maf_input_layer}
        \end{figure}

    \subsection{Conditional Normalizing Flow}
        \label{subap:normalizing_flows}

        The galaxy generative model is implemented as a conditional normalizing flow. Normalizing flows are probabilistic generative models that describe a complex distribution by transforming it into a simpler latent distribution through a sequence of invertible and differentiable mappings \citep{Kobyzev_2021}. This makes it possible both to evaluate likelihoods and to generate samples from the learned distribution.

        In this work, the target distribution is the conditional distribution of measured galaxy properties given intrinsic galaxy properties and observing conditions for objects with $s_{\rm train}=1$. Let $\hat{\boldsymbol{c}}$ denote the measured galaxy properties, $\boldsymbol{c}$ the intrinsic galaxy properties, and $\boldsymbol{\Theta}$ the observing conditions. The flow defines an invertible transformation
        \begin{equation}
                \boldsymbol{l}
                =
                f_{\boldsymbol{\phi}}(\hat{\boldsymbol{c}}; \boldsymbol{c}, \boldsymbol{\Theta},s_{\rm train}=1),
        \end{equation}
        which maps measured quantities to latent variables $\boldsymbol{l}$ with base density $p_L$, where $\boldsymbol{\phi}$ denotes the learned weights and biases of the normalizing flow. The conditional density of the measured quantities can then be evaluated using the change-of-variables formula,
        \begin{equation}
                p_{\boldsymbol{\phi}}(\hat{\boldsymbol{c}}|\boldsymbol{c}, \boldsymbol{\Theta},s_{\rm train}=1)
                =
                p_L\!\left(f_{\boldsymbol{\phi}}(\hat{\boldsymbol{c}}; \boldsymbol{c}, \boldsymbol{\Theta},s_{\rm train}=1)\right)
                \left| \det
                \frac{\partial f_{\boldsymbol{\phi}}(\hat{\boldsymbol{c}}; \boldsymbol{c}, \boldsymbol{\Theta},s_{\rm train}=1)}
                {\partial \hat{\boldsymbol{c}}}
                \right|.
            \label{eq:nf_final}
        \end{equation}
        During inference, the inverse transformation is used to generate measured galaxy properties by drawing latent samples from $p_L$ and transforming them back to data space conditional on $\boldsymbol{c}$ and
        $\boldsymbol{\Theta}$ for objects with $s_{\rm train}=1$.

        \begin{figure}[h]
            \centering
            \includegraphics[width=\textwidth, trim=300 150 300 150, clip]{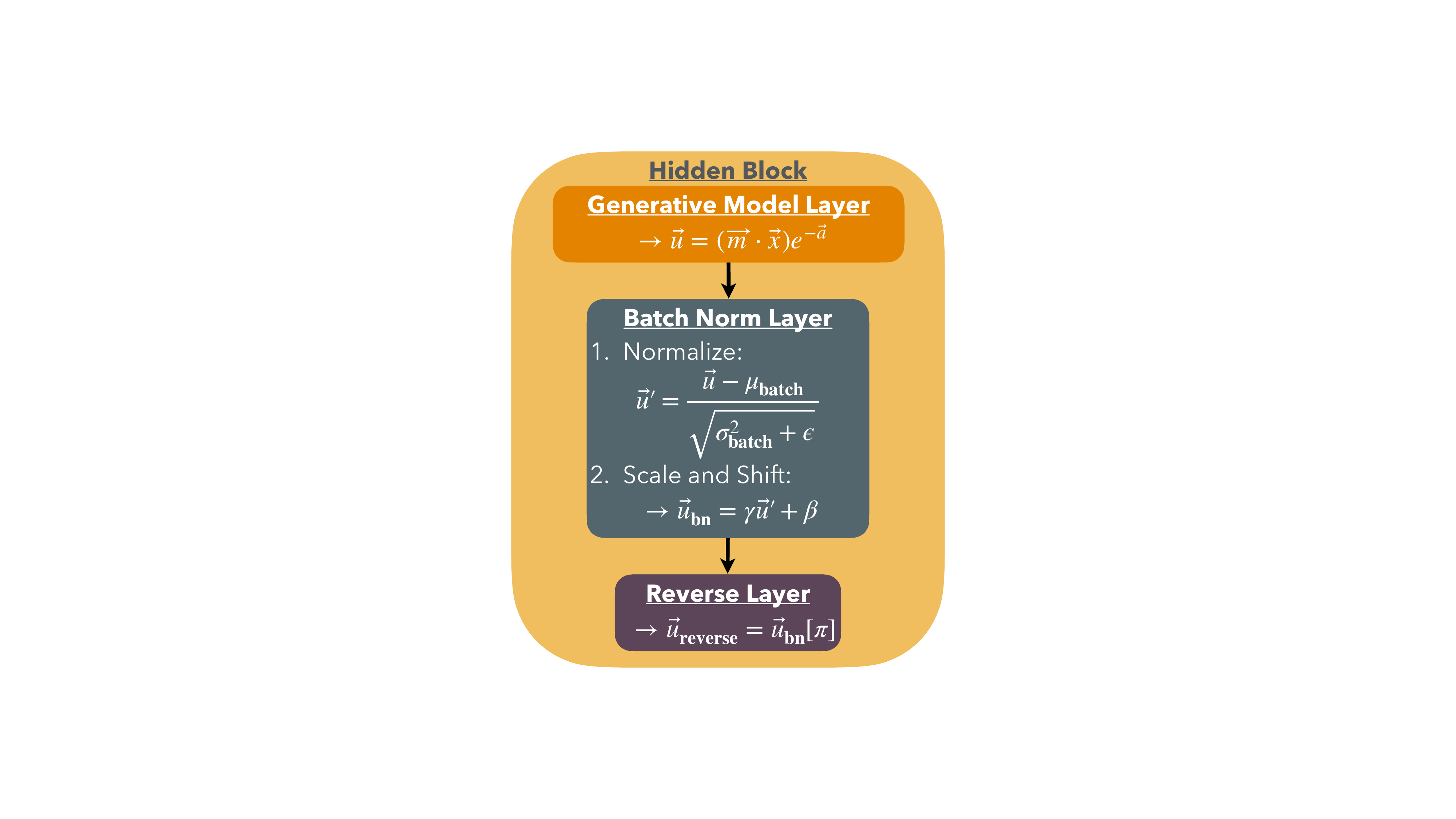}
            \caption{Schematic of one hidden flow block. Each block applies an autoregressive generative-model transformation, followed by batch normalization and a fixed reverse permutation of the feature dimensions. The reverse layer changes the autoregressive ordering between successive blocks and improves feature mixing across the flow.}
            \label{fig:hidden_flow_block}
        \end{figure}

    \subsubsection{Masked Autoregressive Flow}
        \label{subsubap:maf}

        The flow used in \gandalf{} is based on a Masked Autoregressive Flow (MAF) \citep{papamakarios2018maskedautoregressiveflowdensity}. In a MAF, each transformation is parameterized autoregressively, such that the parameters for one dimension depend only on preceding dimensions in a fixed ordering. This structure leads to a triangular Jacobian, making the determinant in Eq.~\ref{eq:nf_final} efficient to compute.

        The autoregressive dependency is implemented using masked connections, following the Masked Autoencoder for Distribution Estimation (MADE) architecture \citep{germain2015mademaskedautoencoderdistribution}. In the conditional case used here, the MADE block receives both the current flow state and additional conditioning information from the intrinsic galaxy properties and observing conditions. The structure of this conditional masked autoregressive layer is illustrated in Figure~\ref{fig:maf_input_layer}.

        In the first autoregressive flow block, the input state is given by the measured galaxy properties, $\vec{u}^{(0)}=\hat{\boldsymbol{c}}$. In each subsequent block, $\vec{u}^{(k)}$ denotes the output of the preceding flow block after its normalization and permutation operations. We refer to $\vec{u}^{(k)}$ as the current flow state because it is updated as the measured properties are transformed through the sequence of flow blocks. For readability, we omit the block index $k$ below. The vector $\vec{z}_I$ is an intermediate activation of the MADE network and should not be confused with the latent variables $\boldsymbol{l}$ introduced above.

        In \gandalf{}, the masked and conditional contributions are combined as
        \begin{align}
            \vec{z}_I &= \vec{z}_M + \vec{z}_{\mathrm{cond}} \\
                      &= (\mathbf{W}_M \odot \mathbf{M}_M)\vec{u} + \vec{b}_M
                      + \mathbf{W}_{\mathrm{cond}}\,[\boldsymbol{c}\,\Vert\,\boldsymbol{\Theta}] ,
            \label{eq:maf_z_components}
        \end{align}
        Here, $\vec{z}_M$ is the contribution from the current flow state and $\vec{z}_{\mathrm{cond}}$ is the contribution from the conditioning variables. The learned weight matrix $\mathbf{W}_M$ maps the current flow state $\vec{u}$ to the first hidden representation of the MADE network. Its element-wise multiplication with the binary mask $\mathbf{M}_M$ sets forbidden connections to zero and thereby enforces the autoregressive ordering. The matrix $\mathbf{W}_{\mathrm{cond}}$ maps the concatenated intrinsic galaxy properties and observing conditions, $[\boldsymbol{c}\,\Vert\,\boldsymbol{\Theta}]$, to the same representation. The two contributions are added to form the intermediate activation $\vec{z}_I$, which is subsequently used to determine the shift and scale parameters of the affine flow transformation.

        This construction allows the transformation parameters of the flow to depend explicitly on the deep-field galaxy properties and local observing conditions, so that the generated measured quantities vary with both galaxy type and survey depth or image quality.

    \subsubsection{Batch Normalization and Reverse Layers}
        \label{subsubap:batchnorm_reverse}

        To stabilize training and improve the mixing of information between dimensions, each autoregressive transformation is followed by additional normalization and permutation layers. The resulting hidden flow block is summarized in Figure~\ref{fig:hidden_flow_block}.
        
        First, a Batch Normalization layer standardizes the output of the transformation,
        
        \begin{align}
            \vec{u}' &= \frac{\vec{u} - \mu_{\mathrm{batch}}}
            {\sqrt{\sigma^2_{\mathrm{batch}} + \epsilon}}, 
            \label{eq:batchnorm} \\
            \vec{u}_{\mathrm{bn}} &= \gamma \vec{u}' + \beta,
            \label{eq:scale_shift}
        \end{align}
        where $\mu_{\mathrm{batch}}$ and $\sigma^2_{\mathrm{batch}}$ are the batch mean and variance, $\epsilon$ is a small numerical constant, and $\gamma$ and $\beta$ are learnable scale and shift parameters.

        The normalized output is then passed through a reverse layer, which applies a fixed permutation of the feature dimensions,
        \begin{equation}
            \vec{u}_{\mathrm{reverse}} = \vec{u}_{\mathrm{bn}}[\pi],
            \label{eq:reverse_layer}
        \end{equation}
        where $[\pi]$ denotes the permutation. This step changes the autoregressive ordering between successive flow blocks. As a result, dimensions that appear late in one block can influence other dimensions in later blocks, improving feature mixing across the full sequence of transformations. Similar normalization and permutation operations are commonly used in flow-based density estimators, including architectures inspired by Real NVP \citep{dinh2017densityestimationusingreal}.

\end{document}